# A Generalist World Model of Human Anatomy from Sparse Medical Observations

Ziqi Wen[1,2,+], Ting Xu[1,2,+], Aidi Lin[3,4,+], Kai Yu[5], Jiawei Liang[6], Jiayu Feng[7,8], Yuliang Wei[9,10], Zhi Da Soh[11], Lianyu Wang[1,2], Xian Lin[1,2], Min Dang[1,2], Yangqin Feng[11], Liangli Zhen[12], Bo Liu[1,2], Qingsheng Peng[11], Xiayin Zhang[11], Can Can Xue[11], Lei Li[13], Hongwei Bran Li[14], Cheng Chen[15], Zhe Xu[16], Weide Liu[17], Yuqian Chen[18], Yan Wang[19], Tian Lin[20], Yawen Guo[21], Shujun Wang[22], Yitian Zhao[23], Runqiu Huang[24], Yang Bai[25], Jun Cheng[25], Xinjian Chen[26], Victor Koh[2], Christopher Kai Shun Leung[21], Hong Wu[27], Qiang Wei[28], Fei Tang[29], Dahai Zhao[29], Yanyan Chen[9], Imran Razzak[30], Juan Helen Zhou[31], Calvin Woon Loong Chin[32], Yanda Meng[33,&], Christopher Chen[34,35,&], Yang Wang[24,36,&], Roger S-Y Foo [7,8,&], Huazhu Fu[25,&,#], Haoyu Chen[3,4,37,&,#], Ching-Yu Cheng[1,2,11,38,&,#], Meng Wang[1,2,&,#]

[1] Centre for Innovation and Precision Eye Health, Yong Loo Lin School of Medicine, National University of Singapore, Singapore, Singapore.

[2] Department of Ophthalmology, Yong Loo Lin School of Medicine, National University of Singapore, Singapore, Singapore.

[3] Joint Shantou International Eye Center of Shantou University and the Chinese University of Hong Kong, Shantou, China.

[4] Fifth Clinical Institute of Shantou University Medical College, Shantou, China.

[5] Division of Computational Health Sciences, Department of Surgery, University of Minnesota, Minneapolis, USA.

[6] Children's Hospital, Zhejiang University School of Medicine, National Clinical Research Center for Child Health, Hangzhou, China.

[7] Yong Loo Lin School of Medicine, National University of Singapore, Singapore, Singapore.

[8] Cardiovascular Metabolic Disease Translational Research Programme, National University of Singapore, Singapore, Singapore.

[9] Institute of Intelligent Machines, Hefei Institutes of Physical Science, Chinese Academy of Sciences, Hefei, China.

[10] University of Science and Technology of China, Hefei, China.

[11] Singapore Eye Research Institute, Singapore National Eye Centre, Singapore, Singapore.

[12] Centre for Frontier AI Research, Agency for Science, Technology and Research, Singapore, Singapore.

[13] Department of Biomedical Engineering, National University of Singapore, Singapore, Singapore.

[14] Department of Diagnostic Radiology, National University of Singapore, Singapore, Singapore.

[15] Department of Electrical and Electronic Engineering, The University of Hong Kong, Hong Kong, China.

[16] School of Computer Science and Technology, Tongji University, Shanghai, China.

[17] College of Computing and Data Science (CCDS), Nanyang Technological University, Singapore, Singapore.

[18] Academy of Medical Engineering and Translational Medicine, Tianjin University, Tianjin, China.

[19] School of Artificial Intelligence, Sichuan University, Chengdu, China.

[20] Department of Ophthalmology, Shenzhen Nanshan People's Hospital, Shenzhen, China.

[21] Department of Ophthalmology, LKS Faculty of Medicine, The University of Hong Kong, Hong Kong, China.

[22] Department of Biomedical Engineering and Sports Technology, The Hong Kong Polytechnic University, Hong Kong, China.

[23] Ningbo Institute of Materials Technology and Engineering, Chinese Academy of Sciences, Ningbo, China.

[24] Department of Radiology, Zhujiang Hospital of Southern Medical University, Guangzhou, China.

[25] Institute of Advanced Intelligence and Computing (IAIC), Agency for Science, Technology and Research (A*STAR), Singapore, Singapore.

[26] School of Medicine, University of Electronic Science and Technology of China, Chengdu, China.

[27] The Second Norman Bethune Hospital of Jilin University, Changchun, China.

[28] Department of Neurology, The First Affiliated Hospital of Anhui Medical University, Hefei, China.

[29] Respiratory and Critical Care Medicine, Anhui Chest Hospital, Hefei, China.

[30] Mohamed bin Zayed University of Artificial Intelligence, Abu Dhabi, The United Arab Emirates.

[31] Centre for Sleep and Cognition & Centre for Translational MR Research, Department of Medicine, Healthy Longevity TRP, Yong Loo Lin School of Medicine, National University of Singapore, Singapore.

[32] National Heart Research Institute Singapore, National Heart Centre, Singapore, Singapore.

[33] Bioengineering Program, Biomedical Sciences Division (BioMed), King Abdullah University of Science and Technology (KAUST), Thuwal, Saudi Arabia.

[34] Department of Pharmacology, Yong Loo Lin School of Medicine, National University of Singapore, Singapore, Singapore.

[35] Memory Aging and Cognition Centre, National University Health System, Singapore, Singapore.

[36] Department of Radiology, Shanghai Tenth People's Hospital, Tongji University School of Medicine, Shanghai, China.

[37] Department of Ophthalmology and Visual Sciences, The Chinese University of Hong Kong, Hong Kong, China.

[38] Ophthalmology & Visual Sciences Academic Clinical Program (EYE ACP), Duke-NUS Medical School, Singapore, Singapore.

[+] These authors contributed equally.

[&] Co-supervised this work.

[#] Corresponding authors and contributed equally: wang.m@nus.edu.sg; chingyu.cheng@nus.edu.sg; haoyuchen@cuhk.edu.hk; hzfu@ieee.org

# Abstract

Medical images provide partial observations of human anatomy, yet whether artificial intelligence can model the underlying anatomy of an individual patient from incomplete observations remains largely unexplored. Here we introduce VESALIUS, a generalist anatomical world model that infers a spatially grounded, patient-specific anatomical state from sparse medical observations. This shared representation supports prediction of unobserved views across space, imaging conditions and time, clinical measurement, reliability assessment and acquisition guidance. The 1.4-billion-parameter model was pretrained on 918,998 single-acquisition records and 60,302 multi-examination sets from 547 datasets spanning 18 anatomical regions, the whole body and seven imaging categories. VESALIUS performed better in all 118 reported head-to-head comparisons with 45 published methods under sparse-input conditions. From six brain magnetic resonance imaging (MRI) slices spaced 30 mm apart, peak signal-to-noise ratio (PSNR) was 4.77–6.35 dB higher than with three established methods. From three cardiac cine MRI views, left ventricular ejection fraction was estimated with a mean absolute error of 2.47 percentage points relative to automated measurements of complete examinations. Examination-level reliability scores correlated with observed PSNRs (Spearman’s $\rho=0.86–0.95$ across 16 settings). In retrospective slice-selection experiments, two additional slices selected using model-derived scores reduced volume-measurement errors by up to 56% relative to largest-gap sampling. These findings establish a foundation for anatomical world modelling that connects what can be inferred about a patient with what should be observed next. Supplementary materials, an interactive demonstration and an introductory video are available on the project page: https://vesalius.pai-healthcare.com.

# Introduction

Medical images reveal human anatomy, but no single imaging examination captures it in its entirety. Each image represents a partial observation of the underlying anatomy at a particular spatial location, orientation, imaging contrast and time. Clinical imaging protocols determine which observations are acquired, balancing diagnostic information against examination time, patient burden and, where applicable, radiation exposure[1,2]. Clinicians must therefore infer anatomical structures and relationships that extend beyond the acquired images, requesting additional examinations when the available evidence is insufficient. Recent advances in foundation models have substantially expanded the capabilities of artificial intelligence (AI) in medical imaging, enabling increasingly generalizable image interpretation across diseases, modalities and clinical tasks[3,4]. Yet the primary object of inference remains largely the acquired image rather than the anatomy it reveals. A fundamental question is whether AI can learn a generalizable representation of human anatomy from incomplete observations, reason about what has not been observed and determine what additional evidence is needed.

World models learn internal representations of an environment and its dynamics to predict how the environment evolves in response to actions[5]. When observations are incomplete, these representations can also support inference about aspects of the environment that are not directly observed. In medical imaging, the state of interest is the anatomy of an individual patient, and an action corresponds to an imaging acquisition. An anatomical world model should therefore support four interdependent operations: predicting unobserved anatomical views, extracting clinically meaningful measurements, assessing the reliability of its predictions and guiding the acquisition of additional observations. Unlike actions that physically alter an environment, acquiring another medical image primarily changes what is known about the patient. The anatomical representation should consequently be updated as new evidence becomes available. Crucially, these operations must remain grounded in patient-specific observations. An anatomically plausible prediction is not necessarily an anatomically correct prediction for the individual being examined. The scientific challenge is thus to establish a shared representation that supports anatomical inference while recognizing and progressively resolving the limitations of the available evidence.

Existing approaches have advanced individual aspects of anatomical inference. Image super-resolution, slice-to-volume reconstruction and generative models enable the recovery or synthesis of volumetric information from incomplete observations[2,6,7]. Medical foundation models increasingly support diverse analytical and generative tasks across imaging conditions[3,4,8], while uncertainty estimation and adaptive acquisition methods address prediction reliability and the selection of additional measurements[9–11]. Emerging medical world models have extended these concepts to treatment-conditioned disease evolution, computed tomography (CT)-centred patient-state modelling and ultrasound probe navigation[12–14]. Beyond medicine, advances in spatial intelligence have demonstrated the ability to learn spatial representations of scenes and predict unobserved views from partial observations[15–17]. However, existing medical approaches have largely addressed specific imaging modalities, prediction objectives or clinical applications. What remains missing is a generalist framework that brings anatomical prediction, clinical quantification, reliability assessment and observation guidance together through a shared patient-specific representation. Establishing such a framework requires moving beyond learning mappings between medical images and their associated outputs towards modelling the underlying anatomy from which different observations and clinical readouts can be derived.

Here we introduce VESALIUS, a generalist foundation model for anatomical world modelling, named in honour of Andreas Vesalius, widely regarded as the father of modern human anatomy. To our knowledge, VESALIUS is the first generalist anatomical world model to unify these four operations across diverse anatomical regions and imaging modalities through a shared, geometry-conditioned representation. We model human anatomy as a patient-specific state that can be inferred from spatially grounded medical observations. Unlike conventional photographs, many medical images capture internal cross-sections, are defined by physical acquisition geometry and reflect tissue properties through modality-specific imaging mechanisms. VESALIUS incorporates these characteristics by encoding sparse medical observations together with their physical coordinates and acquisition descriptors into patient-specific anatomical state tokens. This representation can be interrogated at specified spatial locations, orientations, imaging contrasts and time points to generate unobserved views, delineate anatomical structures, derive clinical measurements and estimate prediction errors. The 1.4-billion-parameter model was pretrained using approximately 919,000 single-acquisition imaging records and additional linked examinations from 547 datasets spanning 18 anatomical regions, whole-body imaging and seven imaging categories. The anatomical state is inferred directly from the available observations without patient-specific parameter optimization, with task-specific readouts or adaptation used where required.

We evaluated VESALIUS on each of these operations. From six brain magnetic resonance imaging (MRI) slices spaced 30 mm apart, VESALIUS predicted unobserved anatomy with a peak signal-to-noise ratio 4.77 to 6.35 dB higher than those of three established super-resolution and slice-to-volume reconstruction methods, and the same queries extended to other orientations, imaging contrasts and time points. From three cardiac cine MRI views, left ventricular ejection fraction differs from the complete examination by 2.47 percentage points on average, less than two experts differ when measuring the same examination[18]. A reliability score predicted for each examination correlated with its actual accuracy (Spearman’s $\rho$=0.86–0.95), while VESALIUS reduced the combined omission rate for brain tumour and stroke lesions of at least 5 mL from 49.2% with interpolation to 13.0%. In retrospective experiments, two additional slices selected from the model’s own uncertainty reduced the error of volume measurements by up to 56%. Across 118 head-to-head comparisons with 45 published methods under sparse input, spanning 18 anatomical regions and the whole body, VESALIUS performed better in every one. Together, these findings establish a foundation for anatomical world modelling in which medical images serve as observations of a patient-specific anatomical state that can be inferred, interrogated and refined.

# Results

## An anatomical state built from physical observations

VESALIUS treats each acquired image as an observation made at a known physical position in the patient (**Fig. 1a**). Each plane enters the model with its image content, its geometry (centre position, orientation and pixel spacing in millimetres) and descriptors of the acquisition, such as slice thickness, echo time and contrast agent. An encoder integrates 1 to 24 such planes into a set of tokens, the anatomical state of that patient. A decoder answers queries: given the physical coordinates and imaging condition of any plane, it returns the predicted image of that plane, a segmentation and a per-pixel estimate of its own error. The model was trained by predicting held-out planes of another orientation or contrast from the given slices (**Fig. 1a**). Measurements and diagnoses are read out from the same state.

The model has 1.4 billion parameters. Its backbone was trained once, on 918,998 single-acquisition records and 60,302 multi-examination sets that link several acquisitions of the same patient, from 547 datasets covering 18 anatomical regions and the whole body in seven imaging categories (**Fig. 1b; Extended Data Fig. 1**). Thirteen further datasets were never used to train the backbone; we refer to them as external (**Extended Data Table 1**). A new patient requires no patient-specific fitting: from six slices on one NVIDIA H200 GPU, encoding took 41 ms and each queried plane 27 ms. Unless stated otherwise, results come from the pretrained model or from readouts, lightweight heads fitted on its frozen state. All results are listed in **Supplementary Tables 1–9**; those from task-adapted models, obtained by further training on the task, and are marked where they occur (**Extended Data Table 2**).

We compared VESALIUS with linear interpolation of the acquired slices, the approach used by clinical viewing software to reformat sparse acquisitions, and with published methods, run with their released weights, fitted to each examination or, where no weights were usable, trained on the VESALIUS training split. Every method received the same slices, or the subset it could accept; specialist models designed for complete scans received the same slices interpolated to be the volume they except. The exceptions (LST-AI[19], KoalAI[20], BreizhCT[20], and MuscleMap[21]) are listed in **Supplementary Table 10**.

In each of five kinds of tasks, VESALIUS was more accurate than published methods given the same slices (**Fig. 1c**). It reconstructed unacquired planes of prostate, spine and knee MRI with a peak signal-to-noise ratio (PSNR) 4.70 to 5.96 dB higher than that of NeSVoR [6], a slice-to-volume reconstruction method. It segmented the jaw and teeth, the hip bone and the pancreas with Dice coefficients 0.144 to 0.283 higher than those of DentalSegmentator[22], MOOSE[23] and TotalSegmentator[24]. From 12 optical coherence tomography B-scans, it recognized maculopathy with an area under the receiver operating characteristic curve (AUROC) of 0.936, compared with 0.913 for the retinal foundation model RETFound[25]. Both were read out by linear probes on frozen features. When generating unacquired cine frames or CT from MRI, its errors were 11% to 30% lower than those of RIFE[26] and BreizhCT. For spleen volume, lung volume and the third lumbar vertebral level, its errors were 54% to 91% lower than those of VISTA3D[27], lungmask[28] and Comp2Comp[29]. In all, we made 118 head-to-head comparisons with 45 published methods in 18 anatomical regions and the whole body, each with at most 16 input slices, frames or views. VESALIUS was better in all 118: the 95% confidence interval (CI) of the paired difference excluded zero in each (**Supplementary Table 11**). Of the 118 comparisons, 114 used the pretrained model with its weights unchanged, and four used a task-adapted model (**Extended Data Table 2**).

## Predicting unacquired planes, contrasts and time points

VESALIUS predicted unobserved anatomy more accurately than interpolation and existing methods across all evaluated settings. Several of the settings tested are sparse as acquired, such as cardiac cine MRI and echocardiography. Elsewhere, sparse inputs were sampled from complete scans at their recorded positions, so that every unacquired plane could be scored against an acquired image. Accuracy was computed on the model’s point estimate. Unless stated, images shown and perceptual measures used the displayed output, produced from that estimate by a display head that leaves the pretrained model unchanged. In the external IXI[30] dataset, six 1-mm axial brain MRI slices were given 30 mm apart (**Fig. 2a,b**). From them, VESALIUS reconstructed the brain volume with a PSNR of 25.45 dB, against 20.68 dB for ECLARE[31], 20.26 dB for NeSVoR and 19.10 dB for SynthSR[2] (difference from ECLARE, 4.77 dB; 95% CI, 4.70–4.84; $n = 100$). Its displayed output was also perceptually closest to the acquired scan. The learned perceptual image patch similarity (LPIPS[32]) was 0.113, compared with 0.275 to 0.779 for linear interpolation and the three published methods (**Fig. 2b**; **Supplementary Table 3**).

The same model reconstructed anatomy across body regions and imaging types (**Fig. 2c**; **Supplementary Table 1**). In all 40 combinations of region, imaging type and test set, PSNR exceeded that of interpolation of the same input. In the 32 combinations evaluated over six query angles, the median gain was 3.47 dB, ranging from 1.24 dB in automated breast ultrasound to 7.09 dB in PET of the head. In the eight combinations evaluated in one fixed query geometry, it reached 8.75 dB in knee MRI acquired as two orthogonal stacks. The gains extended to ultrasound, an imaging type rarely analysed in three dimensions: 5.25 dB in the hip (95% CI, 4.36–6.18; n = 40 scans) and 3.88 dB in tracked freehand ultrasound of the lumbar spine. In 19 combinations of region and imaging type, both LPIPS and kernel inception distance were clearly lower than for interpolation (**Extended Data Fig. 2e**; **Supplementary Table 3**).

Queries were not restricted to the orientation or extent of the input slices. In each of the 32 combinations evaluated by angle, the gain over interpolation remained positive at the least favourable of the six query angles (**Supplementary Table 1**). From 16 thick sections of IXI brain MRI, PSNR was 31.42 dB, compared with 27.27 dB for linear interpolation (difference, 4.15 dB; 95% CI, 4.08–4.23; n = 60; **Fig. 2d; Extended Data Fig. 2a**) and 23.72 dB for NeSVoR (difference, 7.70 dB; 95% CI, 7.57–7.84). Beyond the scanned range, it outperformed replication of the nearest slice, or linear extrapolation where stated, in all 25 evaluations (**Extended Data Fig. 2b**); in the external IXI dataset the gain was 6.65 dB.

Queries could also request an imaging condition that was not acquired. From six MRI slices, VESALIUS generated CT with a mean absolute error of 89.1 Hounsfield units (HU). BreizhCT, a method placed third in the SynthRAD2025[33] challenge, had 114.7 HU (difference, −25.6 HU; 95% CI, −29.4 to −22.0; n = 78; **Fig. 2e**). KoalAI, the winning method, had an error of 122.8 HU. The same model predicted 25 further pairs of conditions across MRI, CT, PET and ultrasound, with the target condition specified in the query; pairs that used a task-adapted model are marked (**Extended Data Fig. 3a**; **Supplementary Table 2**). In every pair, PSNR was higher than for the reference, which was linear interpolation of real slices of the target condition or intensity mapping of the interpolated source. The largest gain, 5.14 dB, was for portal-venous CT predicted from six non-contrast CT slices (95% CI, 4.47–5.84; n = 43). Brain PET predicted from T1-weighted MRI gained 5.86 dB over interpolation of real PET slices in the external CERMEP-IDB-MRXFDG[34] dataset (95% CI, 5.53–6.18; n = 37).

Queries could also be made in time. From four acquired frames, VESALIUS predicted the unacquired frames of cardiac cine MRI with a PSNR of 33.43 dB. RIFE, a video frame interpolation method, reached 30.38 dB (difference, 3.06 dB; 95% CI, 2.18–3.59; 190 slices from 12 test patients; **Fig. 2e**). It also outperformed RIFE in three echocardiography datasets, in chest and abdominal cine MRI and in dynamic PET, by 0.42 to 2.56 dB (**Supplementary Tables 2 and 11**).

Two further results show why one model across contrasts and organs helps. In brain MRI, adding the other two contrasts, acquired at interleaved positions, to six slices of the target contrast improved its prediction by 1.41 to 1.71 dB (n = 24; **Extended Data Fig. 3b**). With only three target slices, the gain for T2-weighted MRI rose to 2.06 dB (n = 39). In a training ablation, the number of brain samples was held fixed and the other body regions were added. This improved brain MRI reconstruction from six slices in external participants by 0.71 dB (95% CI, 0.70–0.72; n = 997: 581 in IXI and 416 in OASIS-1[35]).

## One model outperforms specialist models on the same slices

Given the same sparse slices, one pretrained model was more accurate than models built for individual organs and tasks. Because most specialist models were designed for complete scans, we tested whether they were merely unsuited to sparse input, using three tiers of comparators of increasing stringency (**Fig. 3**). The first tier was published models used with their released weights, which received the same slices or the volume interpolated from them. The second was an nnU-Net[36] trained on the VESALIUS training split for each task, and applied to the same interpolated volumes. The third was cardiac methods retrained in their original configuration on the same sparse views, or fitted to each case. VESALIUS was more accurate than the comparators in every tier.

Of the 118 head-to-head comparisons, 71 concerned segmentation, against 22 published methods in 14 anatomical regions and the whole body. Dice was higher for VESALIUS in every one, by 0.034 to 0.658 (median, 0.151; **Supplementary Table 11; Extended Data Table 3**). In the external IXI dataset, macro-averaged Dice over 32 brain structures from six MRI slices was 0.825, compared with 0.572 for SAMSEG[37] (difference, 0.254; 95% CI, 0.248–0.260; n = 100; **Fig. 3a,b**). From six CT slices, spleen Dice in the external Duke dataset[38] was 0.901, twice the 0.448 of VISTA3D, and Dice was 0.373 against 0.110 for intracranial haemorrhage with BLAST-CT[39].

Detection and recognition followed the same pattern. In 16 comparisons with 12 published models, VESALIUS was better in every one (two with a task-adapted model; **Supplementary Table 11**), and where scored by AUROC the difference ranged from 0.023 to 0.236 (median, 0.113). For the abnormality labels of the CT-RATE[40] test set, macro-averaged AUROC from six chest CT slices was 0.817 (Fig. 3e). COLIPRI[41] and CT-CLIP[40], both pretrained on CT-RATE and applied zero-shot as published, reached 0.732 and 0.672 (difference from COLIPRI, 0.085; 95% CI, 0.077–0.093; n = 1,563). With a linear probe fitted on the same training labels, both remained lower (0.796 and 0.745). From six head CT slices, the macro-averaged AUROC over nine findings in the CQ500[42] test split and the external CT-ICH[43,44] dataset was 0.901, compared with 0.839 for the neuroimaging foundation model NeuroVFM[45]. From 12 MRI slices, clinically significant prostate cancer was identified with an AUROC of 0.795, against 0.656 to 0.706 for the three released PI-CAI[46] baseline models. In three further comparisons, VESALIUS had been trained, or its readout fitted, on training data of the test dataset that the comparator had not seen. It recognized any intracranial haemorrhage with an AUROC of 0.954, against 0.777 for NeuroVFM, in the RSNA-ICH[47] test split. It recognized coronary artery wall calcification in chest CT with an AUROC of 0.913, against 0.678 for AI-CAC[48]. In FDG and PSMA PET/CT, lesion-level F1 was 0.405, against 0.049 for LesionTracer[49], the winning method of the autoPET III[50] challenge.

The second tier, an nnU-Net trained on the same training data, was also less accurate (**Fig. 3c**; **Extended Data Fig. 4a**). From six IXI brain MRI slices, Dice over 32 brain structures was 0.825 for VESALIUS and 0.167 for the nnU-Net. From three cardiac cine views in UK Biobank[51,52], it was 0.838 and 0.495. In four public glioma test sets, whole-tumour Dice from six slices was higher for VESALIUS by 0.278 (95% CI, 0.220–0.341; $n = 48$). Even for the fetal brain structure with the smallest difference, Dice was 0.720, compared with 0.501.

The most stringent tier used cardiac cine MRI (**Fig. 3d**). In the external ACDC[53] dataset, every method received the same single mid-ventricular short-axis slice. Mean Dice was 0.727 for VESALIUS, compared with 0.657 for SwinUNETR[54], 0.656 for a 3D U-Net[55] and 0.576 for NISF[56] (difference from SwinUNETR, 0.069; 95% CI, 0.043–0.098; $n = 50$). In M&Ms-2[57], UK Biobank and the Kaggle Data Science Bowl[58] test set, VESALIUS remained more accurate than SwinUNETR when given only the short-axis slice that SwinUNETR received (**Supplementary Table 4**). With the long-axis views it could also use, its Dice exceeded that of NISF++[59], which received the same views, by 0.118 to 0.174.

## A shared anatomical state supports clinical measurement and disease assessment

Using the patient-specific anatomical state inferred from sparse observations, VESALIUS derived clinical measurements that were consistent with those from complete examinations and showed lower errors than measurements obtained with published tools in head-to-head comparisons. Against clinician measurements in the Kaggle test set, the ejection fraction error from three cardiac cine views was 3.82 percentage points, compared with 4.65 for SwinUNETR ($n = 344$; **Extended Data Fig. 4b**). In UK Biobank, the reference was automated segmentation of the complete examination. Ejection fraction from the same three views differed from it by 2.47 percentage points on average (95% limits of agreement, −6.4 to +6.6 percentage points; $n = 661$ examinations from 624 participants; **Extended Data Fig. 4c**). Left ventricular end-diastolic volume, end-systolic volume and mass from the three views correlated closely with those of the complete examination ($r = 0.97$ for each; **Fig. 4a**). The errors of SwinUNETR, retrained on the short-axis slice of the same training split, were 1.4 to 2.6 times as large for ejection fraction and for each of four volume and mass measurements.

All twelve measurement comparisons among the 118 favoured VESALIUS (two with a task-adapted model; **Supplementary Table 11**). From six CT slices, published tools given the same slices had errors 2.2 to 11 times as large as those of VESALIUS (**Fig. 4d**). The relative error of spleen volume in the external Duke dataset was 6.00%, against 66.87% for VISTA3D (difference, −60.87 percentage points; 95% CI, −67.43 to −53.96; n = 28), and the error of maximal aortic diameter was 1.75 mm against 6.32 mm for SuPreM[60]. Threshold decisions also agreed with the complete scan. From six amyloid PET slices, amyloid positivity agreed with a Cohen’s κ of 0.885, compared with 0.217 with interpolation (n = 98 scans, 14 positive; **Fig. 4b**).

Diseases were also recognized from sparse slices (**Extended Data Fig. 5a**; **Supplementary Table 6**). From up to eight short-axis cine slices in the external ACDC dataset, hypertrophic cardiomyopathy, dilated cardiomyopathy and right ventricular abnormality were recognized with AUROCs of 0.949, 0.946 and 0.904 (n = 90).

In the prostate, readouts from the same state combine into a risk estimate (**Fig. 4c**). In the PI-CAI test set, the image-based score from 24 MRI slices was combined with prostate-specific antigen (PSA) density computed from the model’s own gland volume. This score identified clinically significant cancer with an AUROC of 0.822, compared with 0.711 for PSA density computed from the clinically recorded gland volume (difference, 0.111; 95% CI, 0.054–0.167; n = 290).

## Predictions keep lesions and carry calibrated error estimates

VESALIUS lost about a quarter as many brain lesions as interpolation, and a published detector found no added haemorrhage of 1 mL or more in its predictions. Both matter, because a model that predicts unacquired anatomy must neither lose nor invent pathology. We evaluated lesions cut by the input slices and counted a lesion as lost when its contrast with the surrounding tissue in the prediction was less than half of that in the acquired image. From six MRI slices, VESALIUS lost 13.0% of brain lesions of at least 5 mL, compared with 49.2% for interpolation (difference, −36.3 percentage points; 95% CI, −43.3 to −29.0; 193 lesions in 184 patients; **Fig. 5d**; **Supplementary Table 8**). It also lost fewer lesions in kidney CT from 12 slices, by 20.5 percentage points (95% CI, 10.0–34.5; **Fig. 5d**). In whole-body PET from six slices, the reduction was 12.9 percentage points (95% CI, 5.6–21.9; 147 lesions in 29 patients; **Supplementary Table 8**). To test for invented pathology, we applied BLAST-CT, a published haemorrhage detector, to 49 head CT examinations without haemorrhage. At a threshold of 0.5 mL, it found intracranial haemorrhage absent from the acquired scan in 1 of 49 volumes generated by VESALIUS from six slices and in 3 of 49 interpolated from them. At 1 mL or more, it found such haemorrhage in none of the volumes generated by VESALIUS and in 2 of the interpolated volumes (**Supplementary Table 8**).

VESALIUS remained more accurate than interpolation when the recorded slice positions were perturbed. With a pose error of 2° and 2 mm added to the input slices, it was better than interpolation of the same perturbed slices in all 24 evaluations, by 1.27 to 6.29 dB (**Extended Data Fig. 2c**; **Supplementary Table 8**). At 2° and 2 mm, the model’s predicted error rose across ten datasets, by 36% on average (n = 200; **Supplementary Table 8**; examples in **Extended Data Fig. 6e**). Analysed separately by source dataset, gains over interpolation were present in each of 25 test sets (**Extended Data Fig. 2d**). In the external IXI dataset, the gain averaged over six query angles was 5.70 dB (95% CI, 5.59–5.78; n = 100). In three CT datasets used only for testing, the same gain was 2.93 to 4.60 dB (n = 68 to 260; **Supplementary Table 1**).

The model also reports where it is uncertain. Alongside each image, VESALIUS predicts a per-pixel error scale, with at most one scale factor per region, fitted on calibration data. Nominal 90% intervals contained 92.6% of foreground pixels in brain MRI and 89.5% to 95.3% across body regions (**Fig. 5a,b**; **Extended Data Fig. 6a**). A per-examination reliability score, computed from the model’s own outputs without access to the complete scan, tracked the PSNR of each examination. It was evaluated on examinations as acquired and with added noise, altered contrast or a rotated input. Its Spearman correlation with PSNR was 0.86 to 0.95 across 16 settings (**Fig. 5c**). It identified the 20% of examinations with the lowest PSNR with an AUROC of 0.94 to 1.00 across 17 settings (**Extended Data Fig. 6b**; **Supplementary Table 7**). In four settings, 90% intervals on organ volume from 12 slices contained the reference value in 89.3% to 100% of examinations (**Extended Data Fig. 6d**).

## The model guides further acquisition

Because VESALIUS reports where it is uncertain and takes further observations into the same state, it can help plan an acquisition: where to place the next slice, how much an earlier examination adds and how few frames suffice. We first replayed completed scans. Starting from four evenly spaced slices, we added two slices one at a time, each chosen by a score computed from the model’s own uncertainty about the measured structure. The comparison was adding two slices in the largest gaps, a geometric rule that needs no model. In whole-body CT, the error of skeletal-muscle volume was 26.65 mL with model-selected slices, compared with 38.89 mL with largest-gap slices, a reduction of 31% (difference, −12.24 mL; 95% CI, −17.17 to −7.17; n = 100; **Fig. 6b**). Model-selected slices also reduced the error by 56% for thyroid volume in head-and-neck CT, 32% for lung volume in chest CT, 19% for knee cartilage in MRI and 17% for aortic volume in cardiac CT (**Extended Data Fig. 6c**). Each of these reductions had a 95% CI excluding zero. Adding the prior examination to six current slices improved prediction of unacquired planes by 1.52 dB in brain MRI (95% CI, 1.29–1.76; n = 61) and by 0.66 dB in brain PET (n = 57; **Fig. 6c**). With only three current slices, a model adapted to this setting gained 1.28 dB in lung CT from the prior examination (n = 26; **Extended Data Table 2; Supplementary Table 9**).

In echocardiography, VESALIUS measured ejection fraction from two frames per view. In the CAMUS[61] test set, it generated the end-diastolic and end-systolic frames from two other frames of each view. Ejection fraction measured on them had an error of 4.77 percentage points, compared with 4.66 and 4.76 percentage points when four or eight frames per view were given ($n = 50$). EchoNet-Dynamic[62] and PanEcho[63], designed for complete clips and given the same frames interpolated to a full clip, had errors of 7.52 to 12.99 and 16.38 to 17.67 percentage points (**Fig. 6d**; **Supplementary Table 9**).

## Discussion

We asked whether a generalizable representation of human anatomy can be learned from incomplete observations, used to reason about what was not observed and used to determine what further evidence is needed. VESALIUS shows that it can. One set of weights, trained once on 547 datasets spanning 18 anatomical regions and the whole body, inferred a patient-specific anatomical state from a few slices. From that state it predicted unobserved views, yielded measurements that agreed with the complete examination, reported the reliability of its own predictions and indicated where a further observation was most informative. These four operations have previously been provided by separate methods, each tied to an organ, a modality or an input geometry.

The four operations follow from one design decision: every observation and every query is expressed in the physical coordinates of the patient and in the parameters of the acquisition. A different plane, a different contrast, a different time point and an earlier examination then become the same operation, a query to the state or a further observation added to it. This is why 25 pairs of imaging conditions were predicted with the target condition named in the query, 23 of them by the pretrained model, and why additional contrasts and prior examinations improved prediction through the same interface, with the weights unchanged in brain MRI and brain PET. Spatial intelligence established that a scene can be represented from a few views and rendered from viewpoints that were never captured; our results extend this principle to cross-sectional images, in metric space and across imaging physics. The same decision allows all regions and modalities to be learned by one model, and learning them together helped: with the number of brain samples held fixed, adding the other body regions to training improved brain MRI reconstruction in external participants by 0.71 dB. Information also transferred between conditions within a patient, and more so when the target was sparser: the gain from other contrasts rose from 1.41–1.71 dB with six target slices to 2.06 dB with three.

VESALIUS was more accurate in all 118 head-to-head comparisons with 45 published methods, and the three tiers of comparator answer different questions. Published specialist models were mostly designed for complete scans and received sparse or interpolated input; these comparisons establish which approach is usable when only a few slices exist, not which is better on a complete scan. The nnU-Net trained on the VESALIUS training split removes differences in training data, and the cardiac methods retrained or fitted for the same sparse views remove differences in input as well. VESALIUS remained more accurate in both tiers. The third tier was confined to cardiac cine MRI, where such methods exist. All but four comparisons used the pretrained weights unchanged, so one model, queried in different ways, can take the place of organ-specific models when the acquisition is sparse.

A model that predicts unacquired anatomy must neither lose nor invent pathology, because a prediction that is plausible but wrong for the patient is an error. From six slices, VESALIUS lost 13.0% of brain lesions of at least 5 mL, compared with 49.2% with interpolation, and a published detector found no added haemorrhage of 1 mL or more in head CT volumes generated for 49 patients without haemorrhage. The lesions evaluated were those intersected by an input slice. A lesion that no slice intersects leaves little evidence from which to recover it, and this sets a limit on any inference from sparse observations. Reliability is therefore part of the state rather than an addition to it. Nominal 90% intervals contained 89.5% to 95.3% of pixels across body regions, a reliability score computed without access to the complete scan identified the fifth of examinations with the lowest accuracy (AUROC, 0.94–1.00), and when the recorded slice positions were perturbed the predicted error rose by 36% on average. A reader, or a downstream measurement, is thus told which examinations and which regions should not be relied on.

These results bear on practice in two ways. The first is the reading of examinations that are sparse as acquired, such as cardiac cine MRI, echocardiography and MRI acquired as thick sections or orthogonal stacks. For these, VESALIUS returns the measurement, its interval and the regions in which the anatomy is uncertain, in 41 ms for encoding and 27 ms per queried plane, which is fast enough for use during the examination. Ejection fraction from three cine views differed from that of the complete examination by 2.47 percentage points, less than two experts differ on the same examination. The second is acquisition. In replayed scans, two slices placed according to the model’s uncertainty lowered the error of organ volume by up to 56% relative to slices placed in the largest gaps; a prior examination improved prediction of the current one; and in echocardiography two frames per view gave the same error of ejection fraction as eight. Such guidance applies most readily where planes are prescribed one at a time, as in cardiac cine MRI, ultrasound and optical coherence tomography. Whether it shortens examinations at equal accuracy depends on a rule for when to stop acquiring, which remains to be tested.

Several steps would further strengthen VESALIUS. Most sparse inputs here were sampled from complete scans, and slice selection was replayed on completed scans; the next step is a study in cardiac cine MRI in which the model directs the acquisition as it proceeds. Some reference values came from automated segmentation, and invented pathology was tested for one finding with an automated detector rather than by readers. A blinded reader study of missed and invented findings and a prospective study in cardiac cine MRI are the next steps. Two extensions also follow from the design. Because a prior examination already enters as an observation, the state could be carried across examinations to predict change, including disease progression and response to treatment. Because queries are specified in scanner coordinates and acquisition parameters, the predicted error could be returned to the scanner as the next prescription. Clinicians infer anatomy beyond the images they are given and request more when the evidence is insufficient. VESALIUS makes this inference explicit, quantified and available at the time of acquisition, a step from interpreting acquired images towards guiding what should be observed next.

# Methods

## Overview

VESALIUS is a spatial world model of human anatomy: it treats each acquired image as a partial observation of one patient’s anatomy and predicts observations that were not made. From a sparse set of two-dimensional slices of known position and orientation, not necessarily parallel (1–24 slices in training), it infers a patient-specific *anatomical state*. A *query* then specifies the image to be predicted, in effect a *virtual acquisition*: a plane anywhere in the region under examination, and the modality and contrast in which it is to be imaged. In magnetic resonance imaging (MRI), the contrast is the type of sequence. A plane that was not scanned, a sequence that was not run and a modality that was not used are thus all queries of the same state (**Fig. 1a**). For dynamic sequences and repeated examinations, a query may also refer to another time frame or a later examination. Each predicted image is returned with a segmentation of the same plane and, because it is inferred rather than acquired, with a per-pixel estimate of its error. Diagnoses and examination-level quantities, such as age, are read from the state itself rather than from any predicted image; volumes and the measurements derived from them, such as left ventricular ejection fraction, are computed from segmentations of query planes. One set of transformer weights is shared across 18 anatomical regions, the whole body and seven imaging categories; modality-specific parameters are confined to the input and output layers, and no model parameter is fitted to the patient. The model has 1.377 billion parameters (**Supplementary Methods Table 5**).

Three design choices make the state queryable in this way and let one model serve anatomy as different as the retina and the torso. First, inputs and queries are expressed in physical space: each slice enters the model with the three-dimensional coordinates of its pixels, in a metric frame of the organ, and with a descriptor of how it was acquired. Second, each slice is divided into patches, each represented by a token. Tokens are related by where they lie in space and never by their index in an image or a stack, so that slices of any orientation are combined by the same weights without being resampled into a volume. Third, decoding is driven by queries expressed in the same coordinates and descriptors, and each plane is decoded independently of the others. All plane-level outputs are learned from a single task, *masked-plane prediction*: some planes of a patient are given, and others are to be predicted.

Encoding the input slices once and querying the result by pose builds on neural scene representations[15,16] and query-based decoders[64], and training to predict held-out content builds on masked autoencoding[65]. A scene representation renders new views of a scene in the appearance in which it was imaged; one anatomical state also answers queries for contrasts and modalities that are absent from the input and, within a dynamic sequence, for other time frames. Slice-to-volume reconstruction optimizes a representation for every scan[6], whereas VESALIUS learns the mapping from slices to state once, across patients. Image-to-image translation[66] maps an image to another contrast on the same grid; a query sets the plane and the contrast independently.

## Spatial world model

We formulate VESALIUS as a world model: a learned model that infers an internal state of an environment from partial observations and predicts the outcomes of potential actions[5,67]. Where actions change the environment, as in control, the model also learns how the state evolves. In VESALIUS the environment is one patient’s anatomy within the region under examination, which may be a single organ, a region comprising several organs or the whole body; we refer to this region as the organ. The state is the anatomical state, a set of latent tokens inferred from the acquired slices. An action is a virtual acquisition, the counterpart of a scan prescription at the scanner console: a plane together with the modality, contrast and time point to be imaged. Its outcome is the image on that plane, together with a segmentation and a per-pixel error estimate. Because a virtual acquisition observes the anatomy without altering it, an observation model suffices and no transition model is needed. Change over time, within a dynamic sequence or between examinations, needs no transition model either: slices and queries carry time offsets, and the observation at the queried time is predicted directly rather than rolled out step by step. Within a dynamic sequence, the queried time is set in the query; between examinations, the input slices are dated relative to the queried examination, so that the state is inferred for that examination. We call the model *spatial* because its state is anchored in the three-dimensional anatomy of one patient and its actions are placed in a metric frame of that anatomy.

**Posed observations.** Formally, every two-dimensional image is treated as a *posed observation*, that is, an image of a known plane in three-dimensional space (for a projection such as a fundus photograph, the plane onto which it is projected). Input slice $k$ is a triple $(I_k, P_k, d_k)$. Here $I_k \in [0,1]^{G \times G}$ is the image, with intensities encoded as described in “Intensities”, on a canvas of $G = 224$ pixels per side (colour fundus photographs carry additional chroma channels). The pose is $P_k = (\mathrm{o}, \mathrm{u}, \mathrm{v}, s_u, s_v)$: the centre $\mathrm{o}$ of the plane, two orthonormal in-plane directions $\mathrm{u}$ and $\mathrm{v}$, and the pixel spacings $s_u$ and $s_v$ along them. The third element, $d_k$, is a descriptor of the acquisition (see “Common representation of observations”). The pose assigns a three-dimensional coordinate to every pixel. The pixel in row $i$ and column $j$, with $i, j \in \{0, \ldots, G-1\}$, lies at

$$\mathrm{x}_P(i,j) = \mathrm{o} + \left(j - \frac{G-1}{2}\right) s_u \, \mathrm{u} + \left(i - \frac{G-1}{2}\right) s_v \, \mathrm{v}. \tag{1}$$

The input slices of a sample, which may come from one or several series or examinations of the patient, form a set $\mathcal{O} = \{(I_k, P_k, d_k)\}_{k=1}^{K}$ of $K$ slices in arbitrary positions and orientations. Poses are taken from the image headers or, for acquisitions without scanner coordinates, are set by convention; they are inputs to the network and are not estimated by it.

**State, queries and outputs.** An encoder $\mathcal{E}_\theta$, where $\theta$ denotes the parameters of the model, maps the input slices to the anatomical state:

$$\mathrm{M} = \mathcal{E}_\theta(\mathcal{O}) \in \mathbb{R}^{(784K+16)\times F} \tag{2}$$

a set of 784 tokens per slice and 16 register tokens, each of width $F$ = 1,536. A query $(Q, d_Q)$, the formal counterpart of a virtual acquisition, consists of the pose $Q$ of the query plane and a descriptor $d_Q$, which names the modality and contrast to be predicted and, through its time offsets, the time within the examination. A decoder $\mathcal{D}_\theta$ decodes the state on the query plane; the image is predicted from the decoded tokens, and the examination-level readouts are computed from the state itself:

$$\begin{gathered} \mathrm{Z}_Q = \mathcal{D}_\theta(\mathrm{M};\ Q, d_Q), \\ \hat{I}_Q = h^{\text{img}}(\mathrm{Z}_Q) + \mathcal{R}_\theta(\mathrm{Z}_Q;\ \mathcal{O}, Q, d_Q), \\ \hat{\mathrm{a}} = \mathcal{G}_\theta(\mathrm{M}). \end{gathered} \tag{3}$$

Here $\mathrm{Z}_Q \in \mathbb{R}^{784\times F}$ denotes the decoded tokens of the query plane, $h^{\text{img}}$ is the image head of the requested modality and $\mathcal{G}_\theta$ is the examination-level readout module, which returns the vector $\hat{\mathrm{a}}$ of readouts. The *pixel pathway* $\mathcal{R}_\theta$ refines the image with raw pixels of *matching* input slices: slices of the same examination (and, in a dynamic sequence, of the same time frame) whose modality, contrast and use of a contrast agent agree with those of the query. A segmentation $\hat{Y}_Q$ and a per-pixel error scale $\hat{b}_Q$, the model’s estimate of its own error, are read from the same decoded tokens (equation (5)). The segmentation, the error scale and the examination-level readouts thus depend on the input slices only through $\mathrm{M}$; only the image also draws on raw pixels.

## Common representation of observations

A single network must accept MRI, computed tomography (CT), ultrasound, optical coherence tomography (OCT), positron emission tomography (PET), digital breast tomosynthesis (DBT) and fundus photography, whose fields of view range from a few millimetres (OCT) to 45 cm (CT). We therefore express every input slice and every query in one form, as coordinates in a metric frame of the organ together with a descriptor of the acquisition, and encode all intensities on a common [0, 1] scale.

**Coordinates.** Each organ has its own metric frame, centred on the organ; organs are not registered to a common atlas of the body. A point at position $\mathrm{r}$, in millimetres, has the model coordinate $\mathrm{x} = (\mathrm{r} - \mathrm{r}_{\text{org}})/S_{\text{org}}$, where $\mathrm{r}_{\text{org}}$ is the centre of the organ and $S_{\text{org}}$ is a scale in millimetres per coordinate unit. The scale is set by the data type (1 for most MRI, 2 for most CT, 0.25 for most ultrasound and $2^{-5}$ for OCT and fundus photography), so that all fields of view share one numerical range and a single position encoding. Within the model, poses, spacings and distances are expressed in coordinate units. All slices and queries of a sample share one frame and one scale, and the scale is recorded in the descriptor.

**Placement and resampling.** The organ centre is fixed by a rule for each data type, for example the centre of the template grid for the brain and the centroid of an anatomical structure for CT (**Supplementary Methods Table 3**). Brain MRI is in addition skull-stripped, corrected for the bias field and affinely registered to a template with standard tools[68–70]. Every slice is then resampled onto the canvas on a grid set by the data type; for OCT and DBT, the grid is chosen so that the canvas spans the acquired extent along each axis (**Supplementary Methods Table 2**).

**Intensities.** Each data type has its own mapping of intensities to [0, 1] (**Supplementary Methods Table 2**). MRI is scaled to a robust tissue reference: the white-matter peak for brain volumes and, elsewhere, the 95th percentile of intensities within the body. CT and PET intensities, in Hounsfield units and standardized uptake values, respectively, are compressed by an inverse hyperbolic sine; for CT, this preserves differences between soft tissues while keeping lung and bone within range. Ultrasound and OCT images are scaled by a gain set once per scan.

**Descriptor.** Input slices and queries carry descriptors with the same fields. On an input slice the descriptor records how the image was acquired; on a query it specifies the virtual acquisition, so another contrast or modality is requested by writing it into the query descriptor. The descriptor has four categorical fields: the organ, the modality, the data form (for example, a slice of a volume or a projection) and the *contrast*. The contrast is the class of acquisition (for example, T1, T2, fluid-attenuated inversion recovery (FLAIR), diffusion or a PET tracer), not a contrast agent. The descriptor also holds protocol parameters (for example, echo time, field strength and whether a contrast agent was given), with a mask marking those that are known, and the spatial footprint of the slice, including pixel spacings, slice thickness, slice profile and the scale $S_{\mathrm{org}}$. Finally, it holds three time offsets: days from the queried examination, which lies at day zero; seconds within an examination; and minutes after the injection of a contrast agent. All fields are listed in Supplementary Methods Table 6.

## Encoder and anatomical state

With every slice in this common form, the encoder maps a variable number of input slices, in any arrangement, to the anatomical state (**Extended Data Fig. 7**).

**Tokenization.** Each slice is divided into patches of $8 \times 8$ pixels, one token per patch, giving $28 \times 28 = 784$ tokens per slice. A token is the sum of five embeddings: an embedding of the image patch, computed by a modality-specific input layer; an embedding of the three-dimensional coordinates $\mathrm{x}_P(i,j)$ of all 64 pixels of the patch; an embedding of the mean coordinate of the patch; a role embedding (input or query); and a descriptor embedding. Because the second embedding receives every pixel coordinate of the patch, a token can encode the orientation and the pixel spacing of its patch as well as its location.

**Three-dimensional rotary encoding.** The embeddings carry absolute position; attention also receives relative position through an extension of rotary position encoding[71] to three dimensions. In each attention head, 48 of the 64 pairs of attention query and key dimensions, indexed by $\iota$, are rotated by angles $\varphi_\iota(\bar{\mathrm{x}}) = 2\pi\langle \mathrm{n}_\iota, \bar{\mathrm{x}}\rangle/\lambda_\iota$, which are linear in the position $\bar{\mathrm{x}}$ of the token, taken as the mean coordinate of its patch. The wavelengths $\lambda_\iota$ take 16 values spaced logarithmically from 2 to 512 coordinate units, and each value is used with three directions $\mathrm{n}_\iota$, learnable unit vectors initialized to the three coordinate axes. With $\mathrm{R}(\bar{\mathrm{x}})$ denoting this rotation, an attention query vector $\mathrm{q}$ at $\bar{\mathrm{x}}$ and a key vector $\mathrm{k}$ at $\bar{\mathrm{x}}'$ satisfy:

$$\langle \mathrm{R}(\bar{\mathrm{x}})\,\mathrm{q},\ \mathrm{R}(\bar{\mathrm{x}}')\,\mathrm{k}\rangle = \langle \mathrm{q},\ \mathrm{R}(\bar{\mathrm{x}}' - \bar{\mathrm{x}})\,\mathrm{k}\rangle, \tag{4}$$

because the angles are linear in position and two-dimensional rotations compose additively. The rotary contribution to the attention score between two tokens that carry a position therefore depends on their positions only through the displacement $\bar{\mathrm{x}}' - \bar{\mathrm{x}}$, irrespective of the orientation of the slices on which they lie. Together with the coordinate embeddings, this lets parallel, oblique and intersecting slices share the same weights.

**Anatomical state.** A stack of 20 pre-normalization transformer layers[72,73] with global self-attention (width $F$; 12 heads; attention queries and keys normalized before rotation[74]) processes the tokens of all $K$ slices together with 16 learnable register tokens[75], which carry no position. The output is the anatomical state $\mathrm{M}$ of equation (2). The state is not compressed to a fixed size: each of its slice tokens remains tied to the coordinate of its patch, so that the state grows with the number of slices. Its slice tokens are anchored at the patches of the input slices, yet the state is queried on planes where no token lies: what the slices reveal about unobserved anatomy is distributed over these tokens and the register tokens, as in set-latent scene representations[16].

## Decoder and readouts

The state is read in two ways: on query planes, by the decoder and the heads that read its output tokens, and as a whole, by the examination-level readout module.

**Decoder.** The decoder performs a virtual acquisition on the state. The query plane is tokenized in the same way as an input slice but without an image, so that its tokens carry coordinates, the query role and the descriptor but no image content. Each of the 20 decoder layers applies self-attention among the tokens of the plane, cross-attention from these tokens to all tokens of the state and a feed-forward block; both attention operations use the rotary encoding. Query planes do not attend to one another. The prediction for a plane is therefore independent of which other planes are requested, and any number of planes can be decoded from one state without running the encoder again.

**Image and pixel pathway.** An image head for each output modality maps the $28 \times 28$ grid of decoded tokens to $224 \times 224$ pixels by sub-pixel convolution[76]; we refer to its output as the *draft*. Because one token summarizes $8 \times 8$ pixels, the pixel pathway refines the draft at pixel level in three residual steps. First, for each pixel, the two nearest matching input slices are projected onto the query plane and fused with the draft. Second, per-pixel attention gathers pixel-aligned features of the four nearest matching input slices. Third, a soft data-consistency step draws the output towards acquired pixels, with a weight given by the slice profile at the distance of each pixel from the acquired slice. A query plane on or near an acquired slice thus stays close to it, whereas a query in a modality or contrast that was not acquired receives no pixels from the inputs and is predicted from the state alone. In dynamic sequences (cine MRI and echocardiography), frames of the query plane at other times are not matching slices. The one or two such frames nearest in time are used only when the query plane has no matching slice, weighted by a gate computed from the time difference and the query descriptor.

The segmentation and the error scale are read from the decoded tokens by two further heads:

$$
\begin{gathered}
\hat{Y}_Q = \mathrm{softmax}_{c \in \mathcal{C}}\left(\langle h^{\text{seg}}(\mathrm{Z}_Q), \mathrm{w}_c \rangle / 8 + \beta_c^{\text{seg}}\right), \\
\hat{b}_Q = \exp\left(h^{\text{err}}(\mathrm{sg}(\mathrm{Z}_Q))\right) + \varepsilon.
\end{gathered}
\tag{5}
$$

In equation (5), which holds at every pixel, $\mathrm{w}_c$ and $\beta_c^{\text{seg}}$ are the embedding and the bias of class $c$, the factor $1/8$ is the inverse square root of the embedding dimension of 64, $\varepsilon = 1/255$ bounds the error scale from below and $\mathrm{sg}$ stops gradients. The heads $h^{\text{seg}}$ and $h^{\text{err}}$ and the class set $\mathcal{C}$ are described below.

**Segmentation.** Because the training datasets annotate different structures under different labelling conventions, their labels are mapped onto one shared *class table* of 512 class embeddings, organized as a hierarchy. The segmentation head $h^{\text{seg}}$ produces a 64-dimensional embedding at each pixel, and equation (5) compares it with each row of the table; the set $\mathcal{C}$ of classes to be segmented is specified alongside the query. A sample is supervised only on the classes that its dataset annotates, and substructures that a dataset does not annotate are absorbed by their parent class. One built-in head thereby serves all training datasets.

**Error scale.** The error head $h^{\text{err}}$ models the residual of the image term at each pixel (the absolute residual or, for CT and PET, its windowed form) as exponentially distributed with scale $\hat{b}$, that is, with a Laplace error model[77]. Because gradients are stopped at the input of this head, training it does not affect the backbone (the encoder and the decoder). Under this model, the residual of the image term at pixel $p$ is at most $\hat{b}_p \ln 10$ with probability 0.9, where $\hat{b}_p$ is the value of $\hat{b}_Q$ at $p$; this gives every pixel a nominal 90% interval. For some regions, one scale factor, fitted on calibration data or cross-fitted between halves of the test participants, rescales $\hat{b}$ (see “Pixel intervals, scale factors and intervals on organ volume”).

**Canonical coordinates.** An auxiliary head predicts canonical anatomical coordinates at each pixel. For the brain, these are the position in the template. For other organs, they are the position in the organ frame before the random rotations applied in training; because they are supervised only up to a translation of the sample, the head learns the orientation of the anatomy.

**Examination-level readouts.** The readout module $\mathcal{G}_\theta$ acts on the state directly, without decoding any plane. Eight learnable pooling tokens attend to all tokens of the state, and their outputs form one vector. From this vector, linear heads predict diagnoses in 20 label spaces (for example, intracranial haemorrhage), 21 ordinal grades[78], age and sex, and 24 clinical quantities. A projection of the vector is aligned with embeddings of radiology reports computed by a frozen text-embedding model[79].

## Training and test data

**Training data.** The backbone was trained on 918,998 single-acquisition records from 547 datasets. A record was one series of one examination, one dynamic sequence or one fundus photograph; a record that covers several anatomical regions is counted once in each region in Extended Data Fig. 1a. By imaging category, the records comprised MRI (487,103), ultrasound (170,515), CT, including cone-beam CT of the teeth and jaw (98,747), OCT (96,559), fundus photography (45,410), DBT (19,372) and PET (1,292). They cover 18 anatomical regions and the whole body (Fig. 1b and Extended Data Fig. 1). In addition, 60,302 multi-examination sets link several acquisitions of the same participant: examinations at different times, several series of one examination, several contrasts or reconstruction kernels, and paired modalities such as PET and CT. Most acquisitions in these sets are also counted among the records, so the sets are reported separately. Of the 547 datasets, 540 contribute single-acquisition records and seven enter training only through multi-examination sets. Supplementary Table 12 lists each dataset with its regions, imaging categories, numbers of records and multi-examination sets, licence or terms, and type of access (482 public, 13 public after acceptance of terms, 50 under an application or data-use agreement and 2 in-house).

**Test splits.** Each training dataset was partitioned before training. Official test partitions were kept where they existed. Otherwise, participants were assigned to the test split by a deterministic rule on the participant identifier, either a hash of the identifier or a draw with a fixed seed, stratified by diagnosis or centre where these were recorded; in most datasets 20% of participants were held out, and smaller fractions in some large cohorts (2.5% of UK Biobank participants). All examinations, series and time points of a participant were assigned to the same side. Datasets that provide no participant identifier were partitioned by examination. The last column of Supplementary Table 12 states whether the held-out split of each dataset was used for testing in this paper (142 datasets).

**Calibration and development data.** Before training, 4% of the participants in the training split of each dataset (3% in datasets with at least 5,000 participants; none in datasets with fewer than 25) were selected by a hash of the participant identifier and withheld from training. These calibration participants were used for the scale factors of the pixel intervals, the selection of segmentation heads, the intervals on organ volume, the fitting of the reliability score and the settings of the display head; they never entered training of the backbone. Task-adapted models and cross-modal adapters were selected on a development part held out by participant from the training split of their task, which was not used to train them. Readouts were fitted and selected on the training split only. The exceptions are stated where they occur: the scale factor of the pixel intervals in the kidney and brain PET, cross-fitted between two halves of the test participants; and, for the reliability score in six settings with few or no calibration participants, training examinations.

**Participants appearing more than once.** A registry of all held-out participants was applied whenever a training source was assembled: any image of a listed participant was refused for training. Copies of the same dataset in different data packages, and datasets that redistribute the same participants, were grouped into 56 families and matched by the original participant identifier, so that a participant held out in one copy was held out in all; where identifiers did not match across releases, images were matched by fingerprint. After training, all 1,149 source configurations of the training run were expanded into 1.21 million training entries, and none pointed to a held-out directory. Where this audit found test participants whose images had reached training through another copy of the data, the results concerned were removed or recomputed on the remaining participants, which are marked in Supplementary Tables 1–9 as participants not used in training.

**External datasets.** Thirteen further datasets were never used to train the backbone; we refer to them as external (**Extended Data Table 1**). For each, we searched all training entries for the name, file-name patterns and identifiers of the dataset, and checked that none of the datasets aggregated in training listed it as a constituent; none was found. For ACDC, the only cardiac dataset with a possible shared origin, images were in addition compared by fingerprint and acquisition geometry (no match), and for CPTAC-PDA[80], whose MRI of other participants is in a training dataset, the identifiers of the CT test participants were compared with all identifiers of that collection in training (no overlap). The external datasets were evaluated with the backbone unchanged; where a readout was needed, it was fitted within the dataset (see “External datasets and test splits”). Test sets drawn from the held-out split of a training dataset are referred to as test splits; only these 13 datasets are called external. Each row of Supplementary Tables 1–9 is one result (666 in total).

## Masked-plane prediction

**Task.** The query interface defines the training task directly. A training sample consists of $K$ input slices and eight query planes, drawn from one examination or, where a patient has several series or examinations, from across them. Each query relates to the inputs in one of four ways: it continues the same series; it shows the same contrast in another geometry; it shows another contrast, contrast-enhancement phase or modality; or it belongs to a later examination. In at least half of the samples with later-examination queries, no slice of that examination is given, so that the later examination must be predicted from earlier ones rather than completed from its own slices. In dynamic sequences, queries are also drawn from other time frames. For volumetric scans, the images and labels on any plane are obtained by resampling the volume, so that query planes can be placed freely. For acquisitions that exist only as two-dimensional stacks, held-out acquired slices serve as targets.

**Inputs and queries.** Training emphasizes sparse inputs. The number of input slices $K$ is drawn once per update and shared by all samples of that update: $K = \lfloor 25^U \rfloor$ with $U$ uniform on $(0,1)$, so that $K$ lies between 1 and 24. A single slice is given in 21.5% of updates and at most four slices in half of them. For volumetric scans, the inputs form a parallel stack (31% of samples), axis-aligned planes at random positions (39%) or oblique planes (30%), and each query plane is axis-aligned or oblique with equal probability. Query planes are drawn independently of the input slices and may lie anywhere inside the scanned volume; some are instead placed just beyond the outermost slice of a parallel stack (out-of-range queries).

**Augmentations for clinical conditions.** Five elements of sample construction prepare the model for clinical use. The coordinates of all inputs and queries of an MRI or CT sample are randomly rotated and translated together (a rigid transformation of the frame) while the images are left unchanged; the model is thus not tied to the placement and orientation of the frame. The reported poses of the input slices are randomly perturbed while their images are sampled at the true poses, which makes the model tolerant of errors in reported poses. To make the model work with incomplete or wrong metadata, the organ, the protocol parameters and the contrast are randomly dropped from the descriptor, and the protocol parameters are in addition randomly marked as unknown or replaced by wrong values. The modality, the data form and the contrast requested by a cross-contrast query are never dropped. Synthetic three-dimensional blobs are inserted consistently into the inputs and targets of some MRI samples from sources without lesion annotations, to teach the model to preserve small abnormalities. Input slices are randomly sampled as slabs up to 6 mm thick, with the thickness recorded in the descriptor, to represent thick clinical slices.

**Balanced sampling.** The training data differ in size by orders of magnitude between organs and data types. They are therefore organized into 78 *sampling cells*, most of them an organ crossed with a type of data source, whose sampling shares are set so that small cells remain represented alongside large ones (**Supplementary Methods, “Training”**).

## Objective and optimization

**Loss.** The total loss combines image-based terms, which are weighted by sampling cell, with terms that supervise the other outputs:

$$
\begin{aligned}
\mathcal{L} = {} & \frac{1}{|\mathfrak{B}|}\sum_{e\in\mathfrak{B}} \left[\alpha_{\chi(e)}\left(\ell_{\text{img}}^{(e)} + 0.5\,\ell_{\text{deep}}^{(e)} + \ell_{\text{fid}}^{(e)}\right) + 0.1\,\ell_{\text{err}}^{(e)}\right] \\
& +0.05\,\mathcal{L}_{\text{seg}} + 0.02\,\mathcal{L}_{\text{can}} + 0.5\,\mathbb{1}[K \geq 8]\,\mathcal{L}_{\text{exam}}.
\end{aligned}. \tag{6}
$$

Here $\mathfrak{B}$ is a micro-batch of two samples, and each update uses the mean of $\mathcal{L}$ over its micro-batches. Terms written $\ell^{(e)}$ are computed for each sample $e$ (the superscript is omitted below), and terms written $\mathcal{L}$ are pooled over the micro-batch; $\alpha_{\chi(e)}$ is the normalizer of the sample’s sampling cell $\chi(e)$ (see “Cell normalization”). The image term $\ell_{\text{img}}$ sums the absolute residual over the query planes, with foreground pixels weighted twice, and is normalized by the number of query-plane pixels. For CT the residual is averaged over lung, soft-tissue and bone windows, and for PET it includes two uptake windows; every tissue range is thereby supervised on its own scale. The deep-supervision term $\ell_{\text{deep}}$ applies the same loss to the draft. The fidelity term $\ell_{\text{fid}}$ collects further image-based terms that act on specific samples (**Supplementary Methods, “Training”**). Among them are lesion-conspicuity terms, which penalize any change, including fading, in the intensity difference between an annotated lesion and its surroundings relative to that in the acquired image.

**Other terms.** The error term $\ell_{\text{err}}$ is the negative log-likelihood of the image residual under the Laplace error model, with scale $\hat{b}$. The segmentation term $\mathcal{L}_{\text{seg}}$ is the sum of cross-entropy and soft Dice losses over the classes annotated for each sample, plus a term that calibrates the volumes of the hippocampi and the cerebral ventricles. The canonical-coordinate term $\mathcal{L}_{\text{can}}$ is a weighted Gaussian negative log-likelihood of the canonical coordinates. The examination-level term $\mathcal{L}_{\text{exam}}$ is a fixed weighted sum of the losses of the examination-level heads, including binary cross-entropy averaged with an asymmetric loss[81] for diagnoses and a contrastive alignment loss with report embeddings[82]. It is applied only in updates with at least eight input slices (35.4% of updates), because fewer slices often do not determine the examination-level labels.

**Cell normalization.** Sampling sets how often each cell is seen; a normalizer sets how strongly it contributes to the gradient. The image residual differs widely in scale between data types. The three image-based terms $\ell_{\text{img}}$, $\ell_{\text{deep}}$ and $\ell_{\text{fid}}$ of a sample are therefore multiplied by the *cell normalizer* $\alpha_{\chi(e)}$. The normalizer is the mean of the running image losses of all cells observed so far, divided by the running image loss of the sample’s cell and clipped to a range whose lower bound is set for each cell (**Supplementary Methods, “Training”**). This raises the weight of data types with small residuals relative to those with large ones.

**Optimization.** VESALIUS was trained from random initialization in a single run of 535,675 optimizer updates on about 39 million samples, with AdamW[83], gradient clipping and mixed precision (Supplementary Methods Table 11). The run had four stages; each stage after the first continued from the weights and the optimizer state of the previous one. *Base training* and a *batch scale-up* used global batch sizes of 32 and 64, respectively. A *coverage extension*, at a global batch size of 256, widened what the model was trained on: it added sampling cells, enlarged the class table and introduced out-of-range queries and the perturbation of reported poses. A *final cool-down* decayed the learning rate to zero. Supplementary Methods Table 10 and equation (S21) give the update counts, learning rates and additions of each stage. The coefficients in equation (6) were not changed once their terms were active. Training ran on up to 64 NVIDIA B200 graphics processing units (GPUs) and used about 3,700 GPU-hours of allocated time.

## Display head

The image term is an absolute error, which favours the median of the conditional distribution of the intensity at each pixel. The model described so far, which we call the *pretrained model*, therefore predicts smooth intensities where the input slices do not determine fine texture, rather than inventing it. A separately trained *display head* adds this texture for viewing; it is used only for figures and perceptual measures, and no segmentation, clinical quantity, diagnosis, peak signal-to-noise ratio or error-scale result uses it.

The output of the display head is a residual added to the pretrained-model image, and this residual is constrained in three ways. Only its high spatial frequencies are kept: it adds texture but leaves the coarser content of the pretrained-model image in place. It is zero on the input slices, where the pretrained-model pixels are kept. In the released inference code, it is limited at each pixel to twice the predicted error scale $\hat{b}$, which ties the added texture to the error that the pretrained model itself estimates. The network is a convolutional U-Net[84] whose inputs include the pretrained-model image, the two nearest input slices projected onto the query plane and the predicted error scale. It was trained with the pretrained model frozen, on planes that the pretrained model predicted from 4–16 input slices of examinations in the training split, in 13 organ and modality groups. The training loss combined a perceptual distance (learned perceptual image patch similarity, LPIPS[32]), an $L_1$ term and an adversarial term computed with a conditional patch discriminator[66].

For some imaging types (PET, OCT, three-dimensional cardiac MRI, cardiac CT, chest CT, abdominal MRI, spine MRI, spine CT, head and neck CT, teeth and jaw CBCT, and hip and shoulder MRI), the displayed images and perceptual measures used a display head trained further on that imaging type alone, where it met a development criterion fixed in advance (Extended Data Table 2). For the cine frames at unacquired time points in Fig. 2e, whose input frames lie in the query plane, the head trained further for three-dimensional cardiac MRI was conditioned on the point estimate of the frame itself in place of neighbouring input slices (nominal distance, 8 pixels), with one noise field for all frames. The inputs, training and settings of the display head are given in the Supplementary Methods, “Display head”.

## Inference and downstream use

**Inference.** Because the state is computed once and each plane is decoded independently, every further plane costs one pass of the decoder. An examination is preprocessed as in training, its descriptors are filled in from the available metadata, with missing fields marked unknown, and the state is computed. Any plane within the region under examination can then be queried, in the contrasts, modality pairs and time intervals represented in the training data. A three-dimensional image is obtained as a stack of parallel query planes. The volume of a segmented structure is computed from such a stack as the sum of the structure’s probabilities multiplied by the voxel volume, with a linear calibration for some structures (see “Fitting of readouts”). On one NVIDIA H200 GPU with bfloat16 precision, encoding six slices took 33 ms and caching the cross-attention keys and values of the decoder a further 8 ms (41 ms in total, once per set of inputs); decoding each plane then took 27 ms, that is, 37 planes per second, or 130 when 32 planes were decoded per call (Supplementary Methods Table 14). These timings are of the network alone and exclude preprocessing.

**Downstream readouts.** The pretrained model was trained once and not modified afterwards; reported results are grouped by what was trained for the task, at one of three levels. At the first level, nothing was trained for the task: images, segmentations and the 24 clinical quantities supervised during training were read from the built-in heads, and images for the perceptual measures through the display head (the general head or one trained further for an imaging type; Extended Data Table 2). At the second level, a module was fitted with the backbone frozen: probes on the frozen state for most diagnoses and for other numeric targets, such as age; a retrained head for some segmentations; and, for some modality pairs, an adapter for image prediction. At the third level, used for a minority of results, the pretrained model was adapted to the task by further training on the training split of the task (task-adapted models; Extended Data Table 2). An adapted model was adopted only if it outperformed the pretrained model on a development split held out from that training split. Display heads trained further for one imaging type change only the displayed images and perceptual measures and leave the pretrained model unchanged. Supplementary Tables 1–9 give the model state of every result and Extended Data Table 2 lists the task-adapted models; the fitting and selection procedures are given in the Supplementary Methods, “Inference and downstream readouts”, and under “Fitting of readouts” below.

## Evaluation

**Statistical analysis.** All comparisons were paired: each method was evaluated on the same test cases with the same input slices, or the subset it could accept (exceptions are listed in Supplementary Table 10), and the difference (VESALIUS minus comparator) was computed per case. Unless stated otherwise, 95% confidence intervals were the 2.5th and 97.5th percentiles of 2,000 bootstrap resamples of test cases (seed 0). Where one participant contributed several units, all units of a participant were resampled together: cine MRI slices, lesions of one patient, scan windows of one examination and the input conditions of one examination; the intervals of the cardiac measurements in Fig. 4a resampled examinations. AUROCs and $\kappa$ were recomputed on each resample. The macro-averaged AUROC over the 18 CT-RATE abnormality labels and the comparison with RETFound in the text and tables used 1,000 resamples (2,000 resamples, used for Fig. 1c, gave the same interval to three decimals); AUROCs pooled over two head CT datasets used 10,000 resamples stratified by dataset (see “Comparators with several diagnostic labels”). A method was counted as better when the 95% CI of the difference excluded zero in its favour; each comparison was decided by its own interval, without adjustment for multiple comparisons.

Proportions of lost lesions are given with Wilson 95% CIs, and paired counts of lost lesions were compared by two-sided exact McNemar tests, which treat lesions as independent. Coverage of intervals on organ volume is given with Clopper–Pearson 95% CIs. Spearman correlations between the reliability score and PSNR were computed over all examinations and input conditions of a setting, and their CIs came from 1,000 bootstrap resamples of examinations with all their conditions. Agreement with the complete examination was summarized by Pearson $r$ and by Bland–Altman 95% limits of agreement, the mean difference $\pm$ 1.96 s.d. of the per-examination differences. Error ratios (Figs. 1c and 4) are ratios of mean errors of VESALIUS to those of the comparator (for cardiac cine MRI, the ratio of root-mean-square errors implied by the mean difference in PSNR; for abdominal cine MRI, the ratio of mean root-mean-square errors), and relative reductions in Fig. 6b are the difference between the errors with largest-gap and with model-selected slices, divided by the former; their CIs came from the paired bootstrap of the corresponding cases.

**Significance marks and P values.** In figures, asterisks give two-sided $P$ values from the same paired bootstrap: $P$ was twice the smaller of the proportions of resampled differences at or below zero and at or above zero, capped at 1 ($*P < 0.05$, $**P < 0.01$, $***P < 0.001$). For lesion counts, we additionally report two-sided exact McNemar tests on lesions.

**Visualization.** Surfaces in Figs. 2a and 3a are iso-surfaces of each method’s own output or label volume, extracted with identical settings and smoothing. In Fig. 2e, CT is shown in a soft-tissue window (width 400 HU, level 40 HU). In Fig. 4a, the segmentation of VESALIUS was read out on 1-mm short-axis planes, and the reference surface came from CineMA on the nine acquired short-axis slices, 10 mm apart, joined by shape-based interpolation. In Fig. 5a, predicted errors were scaled by the factor fitted for each region, in the regions for which one was fitted, and actual errors are local means (Gaussian $\sigma = 2$ pixels). In Fig. 6a, lung surfaces were drawn at a probability of 0.5 from the lung probability queried on axial planes every 2 mm, and distances to the reference surface are local means (Gaussian $\sigma = 4$ mm). Example images in Fig. 5a are from IXI, spine-generic[85], AbdomenAtlas 3.0[86], the KU Leuven lumbar spine dataset[87] and AVT[88], and those in Extended Data Fig. 6e are from IXI, HVSMR-2.0[89] and KiTS23[90].

**Counting head-to-head comparisons.** We counted a head-to-head comparison as one combination of body region, task, test set and published method, evaluated with at most 16 input slices, frames or views. Results of one method on one test set in one region for several labels, structures or input settings counted as one comparison, as did measurements derived from a segmentation that was compared on the same test set against the same method. Supplementary Table 11 shows, for each comparison, the setting reported in the main text, the main figures or Extended Data Table 3, or otherwise one tested setting. Comparisons of VESALIUS with interpolation, with nearest-slice replication or with itself after removing an input were not counted. Published methods were counted by name: the configurations of nnU-Net and the tasks of TotalSegmentator each counted as one method, and the three PI-CAI baseline models as three.

**External datasets and test splits.** Test splits and external datasets are defined under “Training and test data”. Where an external dataset required a readout, it was fitted by nested cross-validation within that dataset, so that no test examination contributed to fitting or selecting the readout applied to it; HARMY used its own training split, and FedBCa[91] used leave-one-centre-out cross-validation. For the comparison with NeuroVFM in RSNA-ICH, the test examinations were restricted to the 684 of 728 whose files belonged to the held-out tier of the data registry; NeuroVFM produced an output for all of them.

**Task-adapted models.** For a few tasks, we adapted the pretrained model by training it further on the training split of that task, by unfreezing the last layers, adding a low-rank adapter or updating all parameters (Extended Data Table 2). A task-adapted model was adopted only if it exceeded the pretrained model on development data held out from the training split, and was then tested once; the pretrained model itself was never changed.

Of the 666 results in Supplementary Tables 1–9, 22 came from task-adapted models. Of the 118 head-to-head comparisons, four used a task-adapted model: multiple sclerosis lesions, lung nodule detection and the two comparisons of kidney MRI volume on the TotalSegmentator MRI test set. The other 114 used the pretrained model, directly or through segmentation heads and readouts fitted on its frozen backbone.

**Numerical and displayed outputs.** All accuracy measures (PSNR, Dice, volumes, measurements and AUROC) were computed on the point estimate of the model. Unless stated in the legend, images shown in the figures and perceptual measures used the displayed output, produced from that estimate by a display head that leaves the pretrained model unchanged: a general head, used for brain MRI among others, or a head trained further from it for one imaging type (Extended Data Table 2).

**Peak signal-to-noise ratio.** PSNR was computed on the 0–1 intensity encoding of each data type (“Intensities”) as $10 \log10(1/\mathrm{MSE})$, with predictions clipped to [0, 1]. For each case, the squared errors of the foreground pixels of all scored planes were pooled into one mean squared error, and PSNR was capped at 60 dB. Foreground pixels were those whose target intensity exceeded 0.01 on the 0–1 encoding inside the acquired field of view (0.02 for sources without this mask, such as PET); the same pixels define the coverage of pixel intervals and the shell around lesions. For ultrasound, OCT and echocardiographic frames, both the prediction and the reference were first smoothed with a Gaussian of 1 pixel. Evaluations scored in Hounsfield units (CT predicted from MRI and the evaluation beyond the scanned range in CT numbers) converted the encoding back to HU; PSNR was then computed in a [−160, 240] HU window over voxels above −950 HU, and the mean absolute error of CT numbers was reported. Because the encoding compresses CT numbers and PET uptake by an inverse hyperbolic sine, PSNR values are comparable within a data type, not across data types.

**Perceptual measures.** We measured realism against the acquired images on held-out planes. LPIPS used AlexNet features; kernel inception distance (KID; reported × 1,000) used Inception features with 100 subsets of $\min(50, N/2)$ planes. Images were cropped to the foreground bounding box of the acquired plane and resized to 224 × 224 pixels. In the external IXI dataset, each of 100 participants contributed eight oblique query planes from the six-slice protocol; LPIPS differences were bootstrapped over participants. Across regions, the displayed output was counted as clearly more realistic than interpolation when KID was at most 0.8 times and LPIPS at most 0.9 times that of interpolation.

## Comparators

**Comparators and their inputs.** First, published comparators used their released weights, official preprocessing and default settings. Models designed for complete scans received the same slices linearly interpolated to the volume they expect; SynthSR, NeSVoR and ECLARE received the acquired slices with their positions in the image header, and NeSVoR and ECLARE were fitted to each examination. LST-AI also received the T1-weighted series that it requires.

Second, nnU-Net was trained on the complete volumes of the VESALIUS training split of each task, in its default configuration or, for spine MRI and breast tumours, in the configuration of the SPIDER[92] and MAMA-MIA[93] benchmarks, as a five-fold ensemble or, for the fetal brain and thigh muscles, as one model on all training cases, and was applied at test time to the volumes interpolated from the sparse slices. Third, six cardiac methods (SwinUNETR, 3D U-Net, NISF, NISF++, X-Diffusion and NDM) were trained in their original configuration on views of VESALIUS training participants (the same views as VESALIUS, or the subset that the method accepts) or, for NISF and NISF++, fitted to each case.

Outputs of reconstruction methods were resampled in world coordinates onto the evaluation grid by trilinear interpolation. Where their intensities were not on the encoding of the reference (for example, SynthSR, which outputs a synthetic MPRAGE contrast), they were mapped by a linear least-squares fit of the output of the method to the pixels of the input slices, using only input-slice pixels of visible tissue (above 0.02), and clipped to [0, 1]; no plane that was not given entered the fit. For IXI, this fit was used for ECLARE, NeSVoR and SynthSR in the six-slice protocol, and ECLARE was also run without it, the higher-scoring reading being reported. Segmentation and detection comparators were scored on their own label or probability outputs, resampled to the same grid. In Fig. 2b, the mean PSNR of linear interpolation was 20.53 dB.

A comparator that failed to run on an examination was scored on the remaining examinations, and the number is reported, unless a pre-specified rule stated otherwise: examinations in which Comp2Comp did not locate L3 were assigned to the below-threshold category for visceral fat and excluded from the localization error, and SPINEPS[94] outputs without vertebrae were scored as empty predictions.

**Comparators with several diagnostic labels.** For comparators that output several diagnostic labels from one examination (VinBDI CNN-LSTM[95], NeuroVFM on head CT, CT-CLIP and COLIPRI on chest CT), each comparator contributed one comparison per body region and test set (the counting rule above). For the chest and for head CT, this was the macro-averaged AUROC over all labels that the comparator outputs and that had at least ten positive and ten negative test examinations; for the two cardiac labels of CT-RATE, the label with the smaller difference is listed. For head CT, the CQ500 test split and CT-ICH were analysed together: AUROC was computed within each dataset and pooled over datasets, label AUROCs were averaged with equal weight, and 95% CIs came from 10,000 bootstrap resamples stratified by dataset.

**Image–text models and probes.** Image–text models (CT-CLIP, COLIPRI) were applied zero-shot with the prompts of their original publications; this was the representative comparison. As additional information, we also fitted linear probes on their frozen image features using the same training labels as the VESALIUS readout. RETFound was used as a frozen encoder: its features from the same 12 OCT B-scans were averaged and read out by a linear probe fitted on the same training labels. In Fig. 1c, the readouts of VESALIUS for intracranial haemorrhage and for coronary artery wall calcification were fitted on the training labels of RSNA-ICH, which NeuroVFM had not seen, and of CT-RATE, respectively; 277 of 684 and 110 of 400 test examinations were positive. The maculopathy result is the macro-averaged AUROC over three labels, with both models read out by linear probes on frozen features, and the jaw result is the lower of the Dice values for jaw bones and teeth.

**Linear interpolation and nearest-slice replication.** For a parallel stack, linear interpolation predicted each voxel from the two bracketing input slices, weighted by distance along the stack normal, and copied the nearest slice beyond the outermost slices; it was computed on the same voxel grid as the complete scan. For inputs in any other arrangement (orthogonal stacks, slices at random orientations, tracked frames), each query pixel was projected orthogonally onto every input plane whose image contained the foot of the projection; the two planes with the smallest perpendicular distance were sampled bilinearly at the feet and combined with inverse-distance weights, and the single plane was copied where only one contained the foot. Planes of another modality or contrast were not used. Nearest-slice replication copied the pixel at the foot on the nearest input plane and served as the reference beyond the scanned range, or linear extrapolation where stated.

## Evaluation of predicted images

**Sparse inputs and query planes.** Unless stated otherwise, input slices were taken along the acquisition axis, evenly spaced over the foreground extent of the examination with 3% margins at both ends. In the evaluation by angle, six parallel slices were evenly spaced over the central 80% of the canvas or of the acquired coverage along the acquisition axis. For each case, a tilt axis was drawn at random in the plane of the inputs, and at each of six angles (0°, 15°, 30°, 45°, 60° and 90°) four query planes were placed, rotated about this axis and centred midway between the first and second, second and third, fourth and fifth, and fifth and sixth input slices. PSNR was computed per case and angle and averaged over the six angles for each method, including NeSVoR, before pairing.

IXI and the other brain MRI test sets were affinely registered to the brain template, whose grid has 160 axial planes 1 mm apart. In the fixed six-slice protocol, the input slices were the 1-mm axial planes 5, 35, 65, 95, 125 and 155 of this grid, at the same positions in every participant; depending on head size, the outermost planes can lie outside the brain (four of six intersect it in Fig. 2a). VESALIUS and every comparator produced the 160 axial planes, and PSNR was computed on the stacked volume over voxels with reference intensity above 0.02 or inside the population-average brain, including the planes of the six inputs. LPIPS and kernel inception distance used eight oblique planes per participant, drawn with a fixed seed.

For thick-to-thin reconstruction, 16 contiguous thick sections were simulated from the thin-slice volume: their centres were evenly spaced over the central 80% of the acquired coverage, and each section averaged the volume over a rectangular profile whose width equalled the section spacing, with the same thickness written into the input descriptor. Section thickness therefore depended on the coverage, from about 3.3 mm in tongue MRI to 17.7 mm in lumbar spine CT (7.1–7.9 mm in IXI); it exceeded the maximum thickness used in training (6 mm) in 12 of the 16 settings. Query planes were thin planes at the six angles above.

Fig. 2c shows the 40 six-slice combinations of body region, imaging type and test set in Supplementary Table 1, 32 of them evaluated over the six angles. The other eight were evaluated in one fixed query geometry: for MRI acquired as two-dimensional stacks (knee, shoulder, hand and limb soft-tissue tumours), six evenly spaced acquired slices of the stack with most slices were given and eight acquired slices were predicted, from a second stack of the same examination where there was one (in knee MRI, the orthogonal stack) and otherwise held out from the same stack; for thigh MRI, lower-limb ultrasound and transrectal ultrasound volumes, eight planes were predicted (four parallel to the inputs midway between them, two orthogonal and two at 45°); and for breast tomosynthesis, six tomosynthesis planes that were not given and two perpendicular planes. Tracked freehand ultrasound of the lumbar spine was evaluated on volumes compounded from the tracked frames. Four external datasets evaluated in the same way (OASIS-1 and three CT datasets) are listed in Supplementary Table 1 and reported separately.

Beyond the scanned range, six slices were placed along the acquisition axis between 10% and 60% of the coverage, starting from either end in alternate examinations, and at each of the six query angles four planes were centred 10, 20, 30 and 40 mm beyond the outermost slice. Each foreground pixel was assigned by its own distance beyond the outermost slice to one of two bands (0–10 and 10–20 mm); pixels farther away were not scored. PSNR was computed per case for each angle and band, pooling the four planes, averaged over the cells that contained pixels and compared with nearest-slice replication on the same pixels. For the kidney, pancreas and vessels, pixels were restricted to the organ, and examinations without the organ in the scored bands were omitted. In PET, six axial slices covered the lower 55% of the field of view and axial planes within 20 mm above the uppermost slice were scored; in OCT, eight B-scans were given and all B-scans within 1 mm beyond the outermost one were scored, against replication of that B-scan and, separately, against pixelwise linear extrapolation from the two outermost B-scans. In abdominal CT scored in CT numbers, six sagittal slices covered one side of the abdomen, and the mean absolute error inside the body within 20 mm beyond the outermost slice was compared on 30° planes.

**Unacquired time frames.** For cardiac cine MRI, VESALIUS received four frames of one slice and predicted other frames of the same slice; frames were drawn at random with a fixed seed, and the frame times were those recorded in the acquisition. All 190 short-axis slices of the held-out test split of a public cine dataset (12 participants; its training split was used in pretraining) were scored. Echocardiography (three datasets), chest and abdominal cine MRI and dynamic PET were evaluated in the same way, with four given frames of one plane or view. Temporal interpolation was linear in time between the two given frames of the same plane that bracket the query time and copied the nearest given frame when the query time lay outside the given frames. RIFE (released weights) received the same two frames and the same time fraction. PSNR was computed over the foreground of the predicted frames, and intervals for cine MRI were obtained by resampling participants with all their slices. In the cardiac cine MRI comparison of Fig. 2e, RIFE and linear temporal interpolation differed by 0.005 dB in mean PSNR, and the four input frames of the example lay at 0.07, 0.44, 0.47 and 0.68 s.

**Prediction across imaging conditions and joint input.** For prediction across imaging conditions, the target condition was specified in the query descriptor and read from the same model. Where a modality pair had a cross-modal adapter (a zero-initialized gated cross-attention on the frozen backbone), it was used only if it improved prediction on a development split; otherwise the pretrained model predicted the target directly. Pairs that used a model adapted with a low-rank adapter are marked (Extended Data Table 2). The reference was linear interpolation of real slices of the target condition, or interpolation of the source condition followed by an intensity mapping fitted per case to the target on the scored foreground (a linear least-squares fit, or a piecewise-linear mapping with 32 bins in the paired MRI–CT evaluations); the latter uses the target images and therefore has more information than VESALIUS. For joint input, other conditions acquired at interleaved positions were added to the target condition and compared with the target condition alone.

**Brain PET predicted from T1-weighted MRI.** Brain PET predicted from T1-weighted MRI was evaluated on 173 test pairs from 109 participants in the test splits of open brain PET–MRI datasets from OpenNeuro, after excluding participants whose T1-weighted images appeared in any training list. The reference was linear interpolation of real PET slices at the same positions, and 95% CIs came from 2,000 bootstrap resamples of participants (seed 0).

**CT predicted from MRI.** CT generated from six axial MRI slices was compared with the acquired CT by the mean absolute error of CT numbers per examination, and by PSNR in the [−160, 240] HU window over voxels above −950 HU. BreizhCT and KoalAI received the original 1-mm MRI pixels at the same positions, interpolated on the original grid. One examination that shared a file with the challenge training data was removed (78 examinations remained, 41 thoracic and 37 abdominal); the released KoalAI weights had been trained on 68 of the 78. In the head and neck, 33 test examinations of the same dataset were evaluated in the same way, with scoring restricted to the part of the head within the field of view of the model; the released head-and-neck weights of KoalAI had been trained on 30 of the 33, and four of the five BreizhCT models on 28. On the original image grid, within the mask released with the dataset, the differences from KoalAI and BreizhCT were −64.4 HU (95% CI, −72.3 to −57.2) and −69.6 HU (−80.4 to −59.8). BreizhCT received the six MRI slices at their original 1-mm resolution (Fig. 2e).

**Prior examination.** An earlier examination of the same patient entered the state as additional input slices from a different time point, with the time difference in the acquisition descriptor. Twelve evenly spaced slices of the prior examination were added to six current slices and eight planes were queried (four parallel, two orthogonal and two oblique); for the head and neck, the complete prior volume was given. The comparator was the same model given the six current slices without the prior examination. Task-adapted models (last encoder and decoder layers; Extended Data Table 2) were used for both arms in the whole-body and abdominal, lung (three and six current slices), breast and knee settings; the brain MRI, brain PET, head and neck and prostate settings used the pretrained model.

## Evaluation of segmentations, measurements and diagnoses

**Fitting of readouts.** Outputs were obtained by three routes: diagnoses, grades and examination-level quantities, such as age, were read from the state; volumes, areas, diameters, landmark positions and lesion counts were computed from segmentations read out on query planes; and intensity-based measurements, such as cortical SUVR, were computed from predicted images. Candidate readouts were a linear probe on the attention-pooled examination embedding, the same probe with pooled input tokens added, a two-layer perceptron and an attention-based multiple-instance head over slices; for each task and number of input slices, we chose among them by five-fold cross-validation on the training split. Thresholds were set on the training split only. Where marked (Extended Data Table 3), volumes from VESALIUS were converted to clinical measurements by a linear calibration fitted on the training split of the dataset; comparator outputs were used as produced by their original pipelines.

Report labels of brain MRI (Extended Data Fig. 5a) were 14 findings with at least ten positive test examinations; a linear readout (L2-regularized logistic regression for each label) was fitted on the training split (2,847 examinations) from 12 slices and tested once on 638 examinations. The clinical-variable comparators of Extended Data Fig. 5b were models of age and sex fitted on the training split of each task.

**Segmentation heads and volumes.** Segmentations were read out on every queried plane and stacked into a volume on the voxel grid of the reference. For each combination of organ and imaging type, we chose between the segmentation head trained with the backbone and two heads retrained on the frozen backbone (5,000 steps; 6,000 steps for brain structures) by their Dice on a calibration set held out from the training split. Volumes were the sum of class probabilities times voxel volume. Dice was computed per structure on the whole volume, with comparator outputs evaluated on the same grid.

**Reference segmentations.** Unless stated otherwise, reference segmentations were the annotations released with each dataset. For the 32 brain structures, the reference was SynthSeg[96] applied to the complete scan. For sparse-view cardiac cine segmentation and measurements in UK Biobank and ACDC, the reference was the automated segmentation of the complete short-axis stack by CineMA[97] (released model); in M&Ms-2, reference measurements were derived from the expert annotations released with the dataset, and in the Kaggle set they were the clinician measurements.

**Detection metrics.** For FDG and PSMA PET/CT (DEEP-PSMA[98] test split, 27 participants, each with an FDG and a PSMA examination; the training split of this dataset was used in pretraining, and LesionTracer was not trained on it), each test examination was divided into abdominal, chest and pelvic windows, and a window was scored if its reference lesions reached 0.5 mL (151 windows). Twelve input slices alternated between CT and PET, and VESALIUS predicted 128 PET query planes; its lesion probability was the sum of the probabilities of the lesion classes of its segmentation, thresholded at 0.5. LesionTracer (released five-fold ensemble) received CT and PET volumes interpolated from the same CT and PET slices, and its lesion probabilities were sampled on the same planes and thresholded at 0.5. Reference lesions were connected components of at least 0.1 mL. A predicted component detected a reference lesion if they overlapped or their centroids were within 10 mm; lesion-level F1 was 2TP/(2TP + FN + FP) per window, and intervals came from resampling examinations with all their windows.

For multiple sclerosis lesions (MSLesSeg[99] official test set, 22 participants), VESALIUS (task-adapted model) and LST-AI were scored on the same 128 planes from six or 12 FLAIR slices; LST-AI also received the T1-weighted images interpolated from the same positions and used its default threshold of 0.5, and VESALIUS used a probability threshold of 0.02 selected on development data. A reference lesion counted as detected if a predicted lesion overlapped it; F1 was computed from lesion counts pooled within each participant.

For lung nodules, 100 LIDC-IDRI test examinations not in the training set of the comparator (56 consensus nodules of at least 6 mm in 40 examinations) were evaluated from 12 slices. The MONAI[100] lung nodule detector (RetinaNet trained on LUNA16[101]) was run with its official preprocessing and detector settings on the volume interpolated from the same slices. For VESALIUS (task-adapted model), candidate nodules were connected components of nodule probability of at least 0.1 on the query planes, scored by their maximum probability. A detection was a hit if its centre lay within the larger of the equivalent radius and 5 mm of the centroid of a consensus nodule of at least 6 mm; detections near non-consensus or smaller nodules counted neither as hits nor as false positives. Sensitivity was read at one false positive per examination with one global threshold, recomputed in each bootstrap resample of examinations.

**Head CT examinations covering the whole brain.** Each CQ500 and CT-ICH examination contributed one stored series, and in a few cases this series did not cover the brain. We computed the intracranial volume of every acquired volume (bone-enclosed region above −100 HU, largest connected component) and flagged volumes below 400 mL; flagged examinations were excluded after visual review of axial and sagittal reformats. Eight of 117 CQ500 test examinations and one of 75 CT-ICH examinations were excluded; the same examinations were used for VESALIUS and all comparators.

**Cardiac measurements and reference values.** Sparse-view cardiac comparisons used the held-out confirmation set of UK Biobank (661 examinations from 624 participants), the official Kaggle test set (344 participants), M&Ms-2 (140 participants) and the official test set of ACDC (50 patients). The given views were one mid-ventricular short-axis slice, with the two-chamber and four-chamber views where available. Methods that accept only short-axis images received the short-axis slice; X-Diffusion received the end-diastolic short-axis slice, and NDM the end-diastolic and end-systolic frames. In ACDC, which has no long-axis views, the comparison with NDM used two short-axis slices at these frames, given to both methods. Every method, including VESALIUS, segmented all short-axis slice positions in all 25 frames, and the same function computed the measurements from the segmentation of each method: end-diastole and end-systole were the frames of maximal and minimal left ventricular cavity volume, volumes were summed over slices (pixel area times slice spacing), myocardial mass was 1.05 g/mL times the end-diastolic myocardial volume, and right ventricular end-diastolic volume was the maximal right ventricular cavity volume. For VESALIUS, each measurement was then converted by the linear calibration described under “Fitting of readouts”. In UK Biobank and ACDC, reference values were obtained by automated segmentation of the complete examination with CineMA; in the Kaggle set, they were the clinician measurements released with the dataset; in M&Ms-2, they were derived from expert annotations. SwinUNETR was trained with three seeds, and its errors were computed per seed and averaged. In Fig. 3d, NDM[102] and X-Diffusion were evaluated at end-diastole and end-systole or at end-diastole only, and at these frames Dice for VESALIUS was 0.733 to 0.843. NDM requires the end-diastolic and end-systolic frames of the same short-axis slice and is not shown for ACDC (with these two frames, Dice was 0.796 for VESALIUS and 0.310 for NDM).

**Echocardiography from few frames.** In the CAMUS test set, VESALIUS received two frames per view that were not the end-diastolic or end-systolic frame and generated these two frames; the query times were those of the end-diastolic and end-systolic frames provided with the dataset, and the given frames were evenly spaced between them. Ejection fraction was computed from the left ventricular cavity areas segmented on the generated frames of the two-chamber and four-chamber views, with volume taken as proportional to $(A2C \times A4C)^{0.75}$. EchoNet-Dynamic and PanEcho, designed for complete clips, received the same frames linearly interpolated in time within each view to a full clip; input adaptations such as cropping were chosen for them on the training split. Settings with four and eight frames per view were evaluated in the same way.

**Other measurements from CT.** Measurements in Fig. 4d were read on 128 axial planes evenly spaced over the body bounding box, from six slices. The maximal aortic diameter was the largest diameter of the maximal inscribed circle of the aorta over all planes (twice the maximum of the distance transform of the aortic mask on each plane), computed in the same way from the VESALIUS segmentation, from the output of SuPreM (largest connected component, sampled on the same planes) and from the reference labels; examinations whose reference aorta occupied fewer than 50 pixels were not scored. Relative volume errors were $|V/Vref - 1|$, with VESALIUS volumes computed from class probabilities; the error of total lung volume was that of the sum of the left and right lung volumes.

**Third lumbar level, visceral fat category and amyloid positivity.** Abdominal CT of the ENHANCE.PET[103] test split was evaluated from six or 12 axial slices. Comp2Comp was run with its released spine, muscle and adipose-tissue pipeline and default settings on the volume interpolated from the same slices. For localization, VESALIUS read out its segmentation on 128 query planes, and the L3 level was the centroid along the acquisition axis of its L3 segmentation; for Comp2Comp, it was the centroid of L3 in its spine segmentation, and for the reference, the centroid of the labelled L3. The error was the distance along the acquisition axis, compared in the 26 of 30 examinations in which Comp2Comp located L3. For the comparison with TotalSegmentator (tissue-types task, released weights, applied to the volume interpolated from the same slices), visceral fat area was read on the plane at the level of the labelled L3 for both methods. For the comparison with Comp2Comp, each method read the area at the L3 level that it located itself from the same slices: VESALIUS on the plane at the centroid of its own L3 segmentation, which it located in every examination (median distance from the labelled level, 1.2 mm with six slices and 0.7 mm with 12), and Comp2Comp at the level located by its own pipeline. In both comparisons, the VESALIUS area was scaled by one calibration factor fitted on the training split, with the reading level chosen as at test. Areas were classified at 100 $cm^2$; as pre-specified, examinations in which Comp2Comp did not locate L3 were assigned to the category below the threshold (31 of 326 with six slices).

Florbetapir scans of the Dallas Lifespan Brain Study[104] test split were evaluated from six axial slices evenly spaced over 3–97% of the axial extent. VESALIUS predicted 128 axial planes, and linear interpolation of the six slices was the comparator. Regions came from the T1-weighted MRI of each participant: a SynthSeg parcellation, with PET registered rigidly to the T1-weighted image by mutual information; scans whose registration failed quality control were excluded from all arms. Cortical SUVR was the equally weighted mean of the uptake in frontal, cingulate, parietal and lateral temporal composite regions, each divided by the uptake in the whole cerebellum, computed on the same pixels of the same planes for the prediction, the interpolation and the acquired scan. Positivity was defined as SUVR above 1.11, applied unchanged to all three.

**Prostate.** For clinically significant prostate cancer, the image-based score was read out from 12 slices (six T2-weighted, three ADC and three diffusion-weighted) for the comparison with the PI-CAI baselines. The risk score combined the image-based score from 24 slices with PSA density computed from the model’s gland volume in a logistic regression fitted on the training split. The PI-CAI test set comprised 300 examinations (87 with clinically significant cancer) from the public PI-CAI training release, held out by patient before training of VESALIUS. All 300 lie in the validation fold of fold 0 of the official five-fold split used to train the baseline models, so the released fold-0 weights, which had not been trained on them, were used for the comparison; the released five-fold ensemble, which had seen them, is reported only for reference. The test set had also been used during development of the prostate readouts.

Transrectal ultrasound gland volume was evaluated in the held-out test split of a second prostate dataset with three-dimensional transrectal ultrasound, whose training split was used in pretraining (60 examinations): 12 planes were taken at equal spacing along the acquisition axis of the volume, and the error was the median over examinations of $|V/Vref - 1|$. Zone agreement was evaluated on T2-weighted MRI from Prostate-MRI-US-Biopsy as the proportion of reference gland voxels assigned to the same one of 12 zones (base, mid-gland and apex thirds × left and right × anterior and posterior of the gland centroid) when the zones were defined from the predicted and from the reference gland; we report its median over examinations.

## Evaluation of lesions, error estimates and guided acquisition

**Lesion loss.** Lesions with reference labels were evaluated on 128 planes parallel to the inputs (brain MRI: all axial planes of the 1-mm grid). Each 26-connected lesion component of at least 0.1 mL (brain, 5 mL) was analysed if the input slices cut it, that is, if its minimum distance to an input plane was below 1 mm. Lesion contrast was the mean intensity inside the lesion minus that in a 2–4 mm shell outside it, within the foreground and excluding all lesions; lesions with a reference contrast below 0.03 were not scored. A lesion was counted as lost when its predicted contrast was less than half of its acquired contrast; interpolation was scored on the same lesions. Lesion contrast was computed on the point estimate.

For whole-body PET, lesions intersected by six axial input slices were scored with the same contrast-ratio criterion in a separate implementation, and 95% CIs came from bootstrap resampling of patients.

**Haemorrhage added in predicted volumes.** To test whether reconstructions added haemorrhage, we selected CQ500 test examinations in which all three readers reported no haemorrhage and generated three volumes on the same 128 axial planes: the acquired scan, linear interpolation of six slices and VESALIUS from the same six slices (the point estimate, converted back to Hounsfield units). BLAST-CT (released 15-model ensemble) segmented each volume. We kept voxels at least 3 mm from the nearest input slice and inside an intracranial mask derived from the acquired scan, counted connected components of at least 0.5 mL (pre-specified primary threshold; secondary threshold, 1 mL; both in Supplementary Table 8), and discarded components overlapping the detector’s output on the acquired scan. Examinations were valid if the intracranial mask measured 800–2,000 mL.

**Pixel intervals, scale factors and intervals on organ volume.** For each queried pixel, the error head predicted the scale $b$ of a Laplace distribution of the absolute error, so that the nominal 90% interval was $|\text{error}| \leq b \ln 10$. In nine organ groups, $b$ was multiplied by one scale factor (0.707–0.977): the value, found on a grid from 0.4 to 4, at which the pooled foreground coverage on calibration participants equalled 0.90. For the kidney and brain PET, the factor was cross-fitted between two halves of the test participants, stratified by source; in brain MRI, the eye, the head and neck and brain PET it was bounded below by 1, and the other organ groups used no factor (Supplementary Methods Table 15).

Intervals on organ volume were calibrated on held-out calibration data and applied unchanged to test examinations. They were bounded by the 5th and 95th finite-sample quantiles of the log ratio of predicted to reference volume (prostate gland, with the quantiles taken separately for MRI and transrectal ultrasound; knee cartilage), or had the 90th percentile of the absolute relative error as half-width (teeth and jaw bones in cone-beam CT); all intervals were computed from 12 input slices. These intervals scale the predicted volume by fixed factors calibrated for each setting and do not use the predicted error of the case. Coverage was the proportion of test examinations whose reference volume fell inside the interval.

**Reliability score.** A per-examination reliability score predicted the PSNR of the reconstruction without access to the complete scan. In 11 settings (combinations of body region and imaging type), it was a ridge regression ($\alpha = 1$, features standardized on the fitting set) of the true PSNR on features of the outputs of the model: the leave-one-out self-consistency score (PSNR of an input slice reconstructed from the other inputs), the mean, 90th percentile and spread of the predicted error, the agreement between reconstructions from odd and even input slices, and statistics of the input slices. Four candidate feature sets were fitted on calibration data or, in six settings with few or no calibration participants, on training examinations, and the one maximizing $\min(\rho - 0.85, \text{AUROC} - 0.90)$ in leave-one-examination-out cross-validation on these data was selected and refitted. In six settings, including brain MRI, the leave-one-out score was used directly. Each test examination was scored as acquired, with Gaussian noise ($\sigma = 0.05$) on tissue pixels, with gamma 0.5 applied to inputs and reference, and with the poses of the input slices and query planes rotated together by 30° and shifted, the reference image being unchanged.

**Pose perturbation and test sets by source.** For robustness to imperfect positions, the recorded pose of each input slice was perturbed by a rigid error of fixed size and random direction: a rotation by the stated angle about a random axis and a translation by the stated distance (2° and 2 mm unless stated; in fetal brain MRI also 4° and 4 mm, 5° and 5 mm, and 10° and 10 mm; in OCT, 0.5° and 0.05 mm). Images were sampled at the true poses; VESALIUS was compared with interpolation of the same perturbed slices. The change in predicted error was measured at 2° and 2 mm in ten datasets, 20 examinations each.

Reconstruction was also analysed separately by source dataset, in 25 test sets with at least 12 examinations each (the external IXI dataset and the test splits of 24 source datasets; Supplementary Table 8). The four breast tomosynthesis test sets used a task-adapted model (Extended Data Table 2).

**Replay of slice selection.** We replayed completed scans. Along the acquisition axis, 25 evenly spaced candidate planes spanned the foreground with 3% margins, and the 24 midpoints were used only for evaluation; in prostate MRI, even-numbered acquired slices were candidates and odd-numbered slices were evaluated. Starting from four evenly spaced candidates, two slices were added one at a time at the highest-scoring candidate. Volumes were computed on the 24 evaluation planes, as the sum of the structure probabilities times the voxel volume. The score, chosen per setting on the training split as the one that most reduced the volume error after two additions, was computed from the outputs of the model without reference labels: the predicted error scale within the measured structure in the gap around the candidate (knee cartilage); the reduction of that error scale over all planes not yet given when the slice acquired at the candidate position was added to the inputs (lung and thyroid); or the reduction, on adding that slice, of the predicted standard deviation of the volume, the voxel volume times the square root of $\Sigma p(1 - p)$ over the evaluation planes, where $p$ is the predicted probability of the structure (skeletal muscle, aorta and prostate). The comparator placed each slice at the centre of the largest remaining gap. Volume errors were compared after both additions.

**Training ablation.** To test whether other body regions help brain reconstruction, we trained medium-sized models (135 million parameters) from scratch with one recipe for 6,000 steps: one on all regions and one on brain MRI only. The brain-only run was branched from its constant learning-rate phase at step 1,086 and cooled down over 271 steps, so that at its end (step 1,357) it had seen as many brain samples as the all-region model. Both were evaluated on six axial slices 30 mm apart in external participants (IXI, 581; OASIS-1, 416) by PSNR, with paired bootstrap CIs. The criteria were specified before any arm was trained.

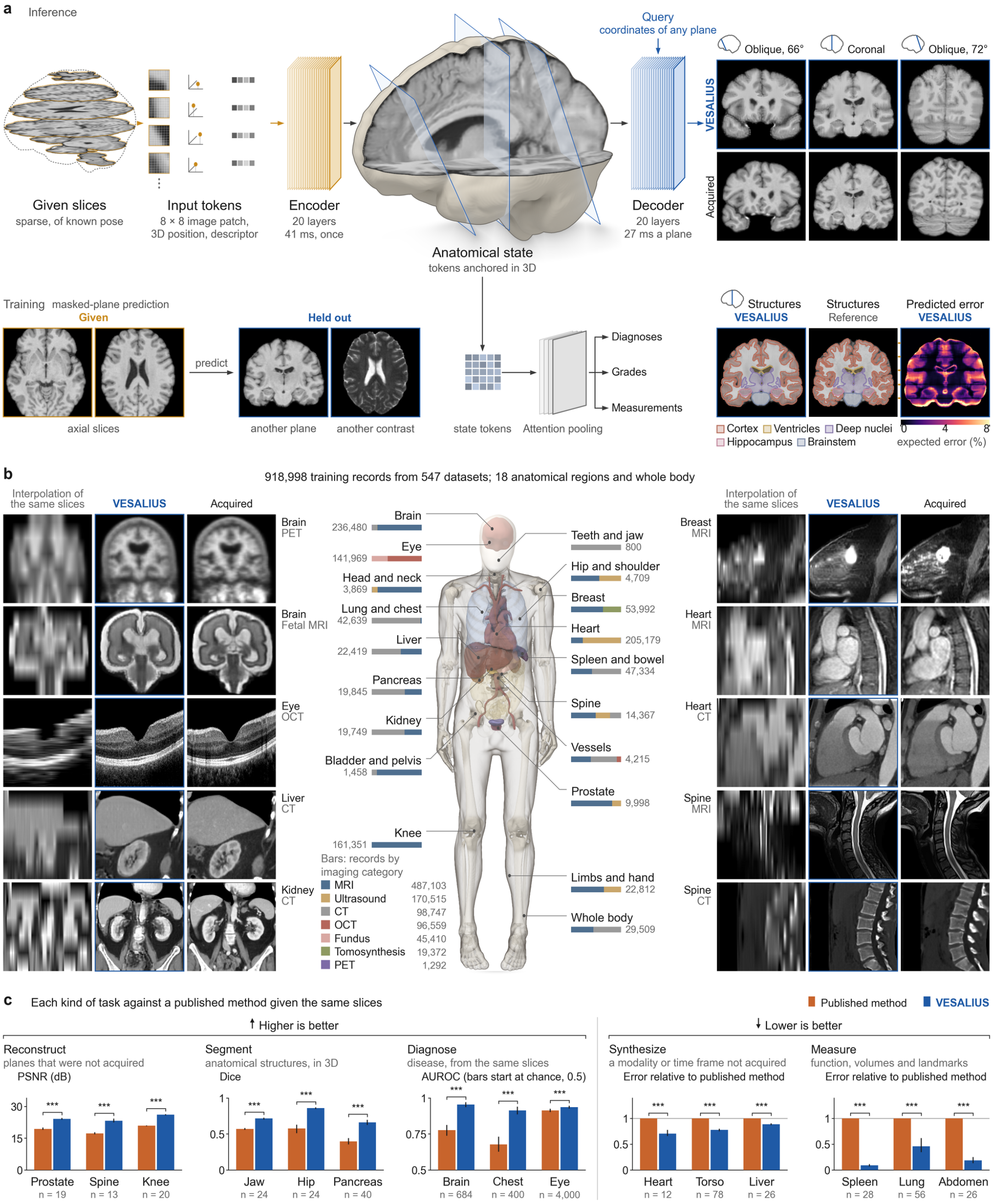

**Fig. 1: An anatomical state built from physical observations.** a, Top, inference: six slices of known pose are cut into patches, each a token carrying its three-dimensional position and an acquisition descriptor. The encoder turns the tokens into an anatomical state, shown as the predicted volume of one external participant, with one quarter removed. The decoder, queried with the coordinates of any plane (glass sheets), returns that plane, shown next to the acquired image. Bottom, from left: training by masked-plane prediction; the readout branch; and predicted structures and predicted error on query planes (amber ticks, given slices). b, Training data by anatomical region (918,998 single-acquisition records from 547 datasets; 18 regions and the whole body); bars, share of each region’s records by imaging category (records spanning several regions are counted in each). Left and right, ten test examinations: linear interpolation, VESALIUS and the acquired image. c, Five kinds of task, each in three settings against a published method given the same input (n below each pair of bars). Reconstruction: NeSVoR. Segmentation: DentalSegmentator (jaw

bones and teeth), MOOSE (hip bone) and TotalSegmentator (pancreas). Diagnosis: NeuroVFM (intracranial haemorrhage), AI-CAC (coronary calcification) and RETFound (maculopathy). Synthesis: RIFE (unacquired cine MRI frames; heart, liver) and BreizhCT (CT from MRI; torso). Measurement: VISTA3D (spleen volume), lungmask (lung volume) and Comp2Comp (third lumbar vertebral level; abdomen). Inputs were six slices, except 16 thick sections (knee), 12 slices (calcification, maculopathy) and four frames (cine MRI). The readouts for haemorrhage and calcification were fitted on training labels of the test datasets. Left three plots, higher is better; bars, mean (AUROC for diagnosis). Right two plots, error relative to that of the published method (= 1); lower is better. Error bars, 95% CI (bootstrap over examinations). Asterisks, two-sided paired bootstrap test: ***$P < 0.001$.

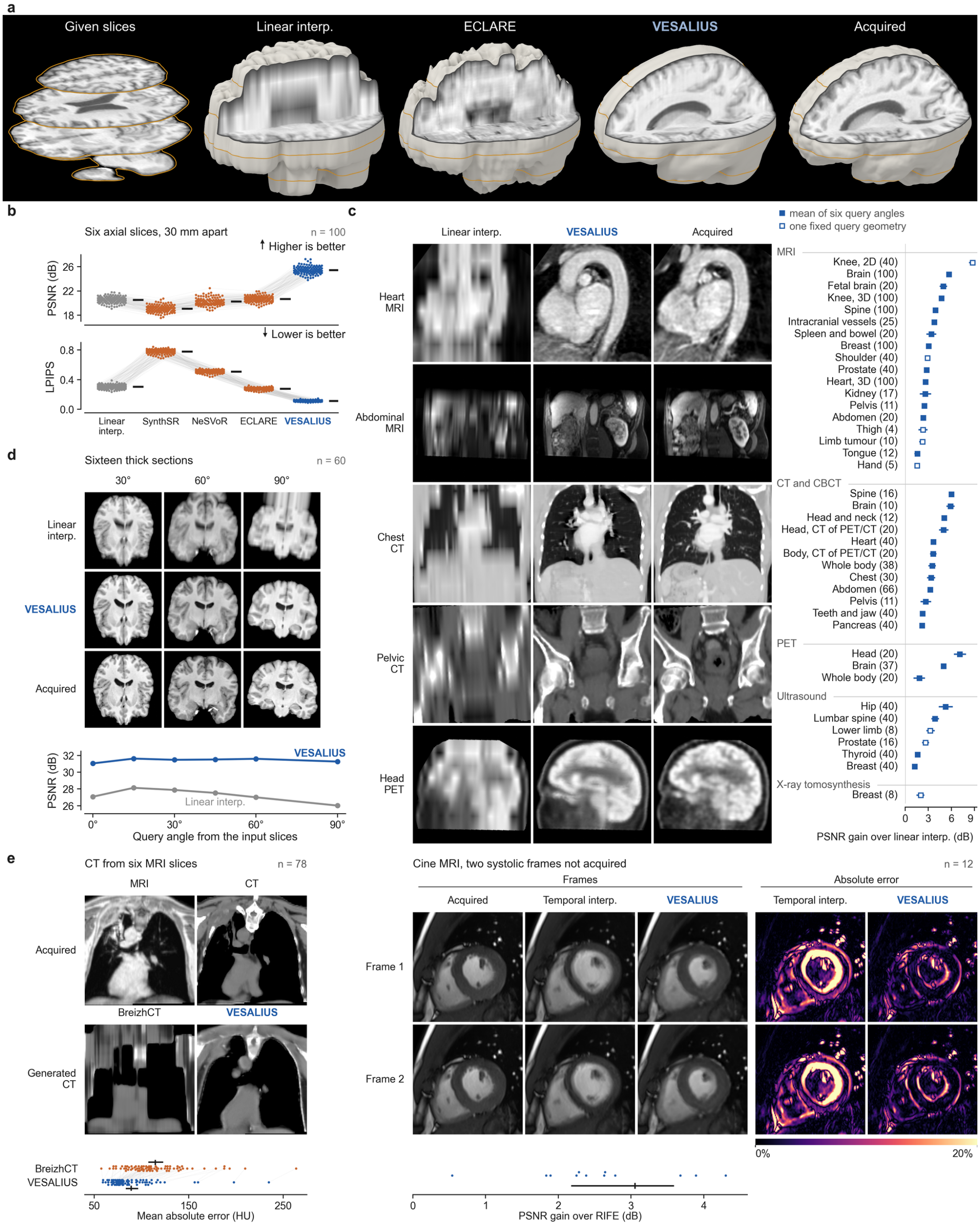

**Fig. 2: Predicting unacquired planes, modalities and time points.** a, One external participant: six axial slices 30 mm apart (amber rings) and three-dimensional reconstructions from them by linear interpolation, ECLARE (highest mean PSNR of the published methods in b) and VESALIUS, next to the acquired scan. b, Top, peak signal-to-noise ratio (PSNR) of the reconstructed brain volume per participant (n = 100; dashes, mean; grey lines, same participant). Bottom, LPIPS (perceptual distance to the acquired scan; lower is better) over eight oblique query planes; for VESALIUS, computed on its displayed image. c, Left, five test examinations reconstructed from six input slices, on a plane perpendicular to them. Right, PSNR gain over linear interpolation for 40 combinations of body region, imaging category and test set (filled, mean over six query angles; open, one fixed query geometry; error bars, 95% CI; n in parentheses). d, Brain MRI from 16 thick sections: query planes at 30°, 60° and 90° to the inputs, and PSNR at six query angles (n = 60);

points, mean; 95% CIs (bootstrap over examinations) lie within the points. e, Left, CT generated from six axial MRI slices of one test examination by VESALIUS and by BreizhCT (run on the interpolated volume), on a coronal plane; below, mean absolute error of CT numbers per examination ($n = 78$; crosses, mean with 95% CI). Right, cardiac cine MRI: two systolic frames that were not given, as acquired, by temporal interpolation of the four input frames and by VESALIUS (displayed output; Methods), with absolute errors (for VESALIUS, of the point estimate); bottom, PSNR gain over RIFE, which differed from temporal interpolation by 0.005 dB (points, mean per patient, $n = 12$; line, mean over all 190 slices with 95% CI, bootstrap clustered by patient). CBCT, cone-beam CT; ‘CT of PET/CT’, the CT series of PET/CT examinations.

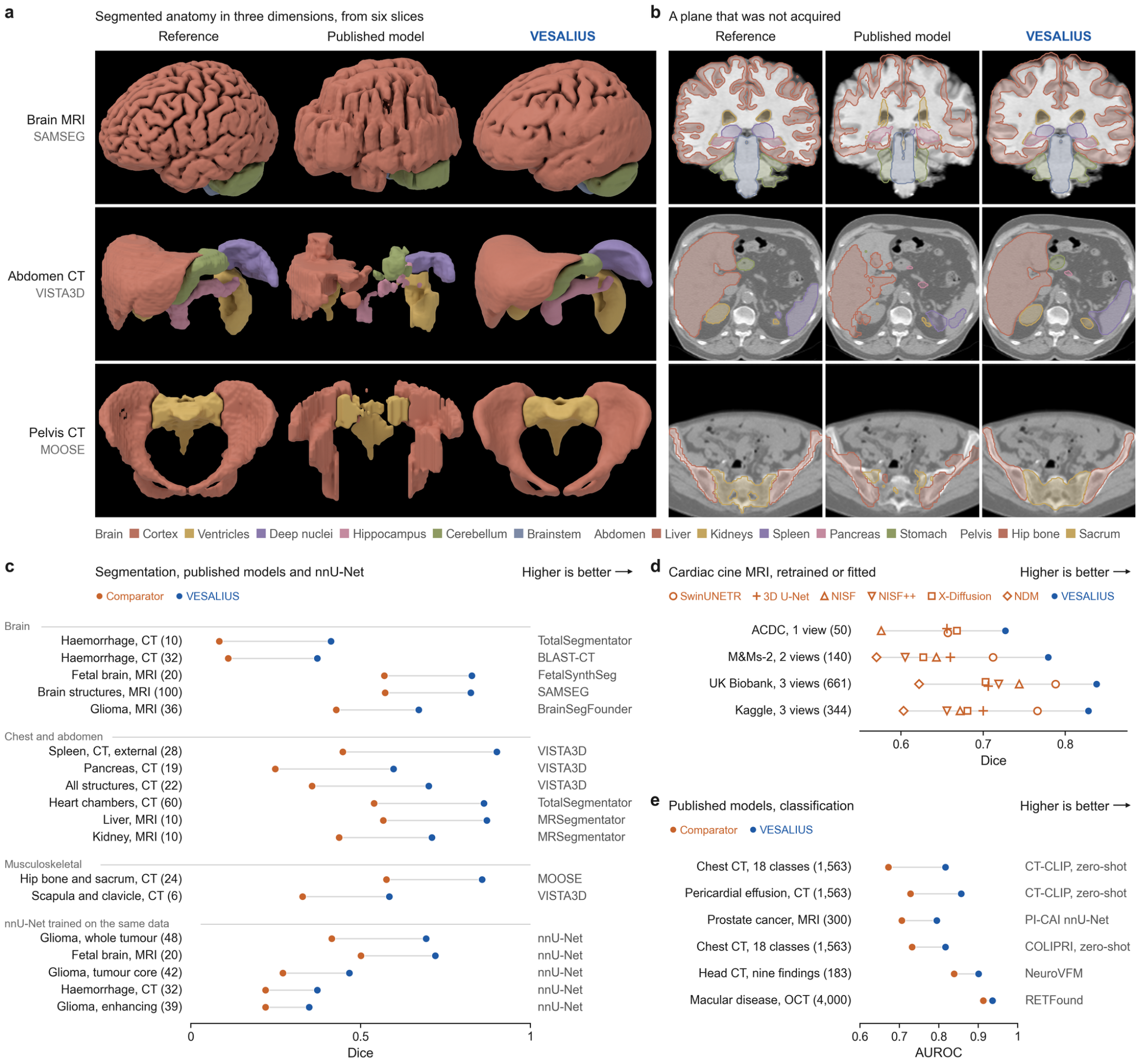

**Fig. 3: One model outperforms specialist models on the same slices.** a, Three-dimensional segmentations from six axial slices of test examinations (brain MRI; abdominal and pelvic CT): the reference segmentation of the complete examination; a published specialist model (SAMSEG, VISTA3D or MOOSE) applied to the volume interpolated from the same slices; and VESALIUS, with labels read out on every plane. b, The same examinations on one plane that was not among the input slices; fill and outline, structure labels. The image underneath is the acquired plane in all three columns; only the labels differ. c, Dice from six input slices for VESALIUS and for published specialist models with their released weights (top three groups), and for nnU-Net trained with its default configuration on the VESALIUS training split (bottom group), all applied to the volume interpolated from the same slices. Bottom-group fetal brain: the structure with the smallest difference. d, Dice in cardiac cine MRI from one to three views for VESALIUS (filled) and for six methods retrained or fitted on the same data (open symbols, coinciding ones offset vertically; ACDC without NISF++ and NDM, Methods); methods that accept only short-axis input received the short-axis slice only. e, AUROC for VESALIUS and for published models used as their authors describe (image–text models zero-shot). Chest CT (macro-average over 18 abnormality classes; pericardial effusion) and head CT (macro-average over nine findings) used six slices; clinically significant prostate cancer, 12 MRI slices; maculopathy, 12 OCT B-scans. Points, mean Dice (c, d) or AUROC (e); numbers of test examinations in parentheses. All differences shown in c–e had 95% CIs (bootstrap over examinations) that excluded zero. Brain and cardiac reference segmentations are automated segmentations of the complete examination (SynthSeg and CineMA, respectively). AUROC, area under the receiver operating characteristic curve.

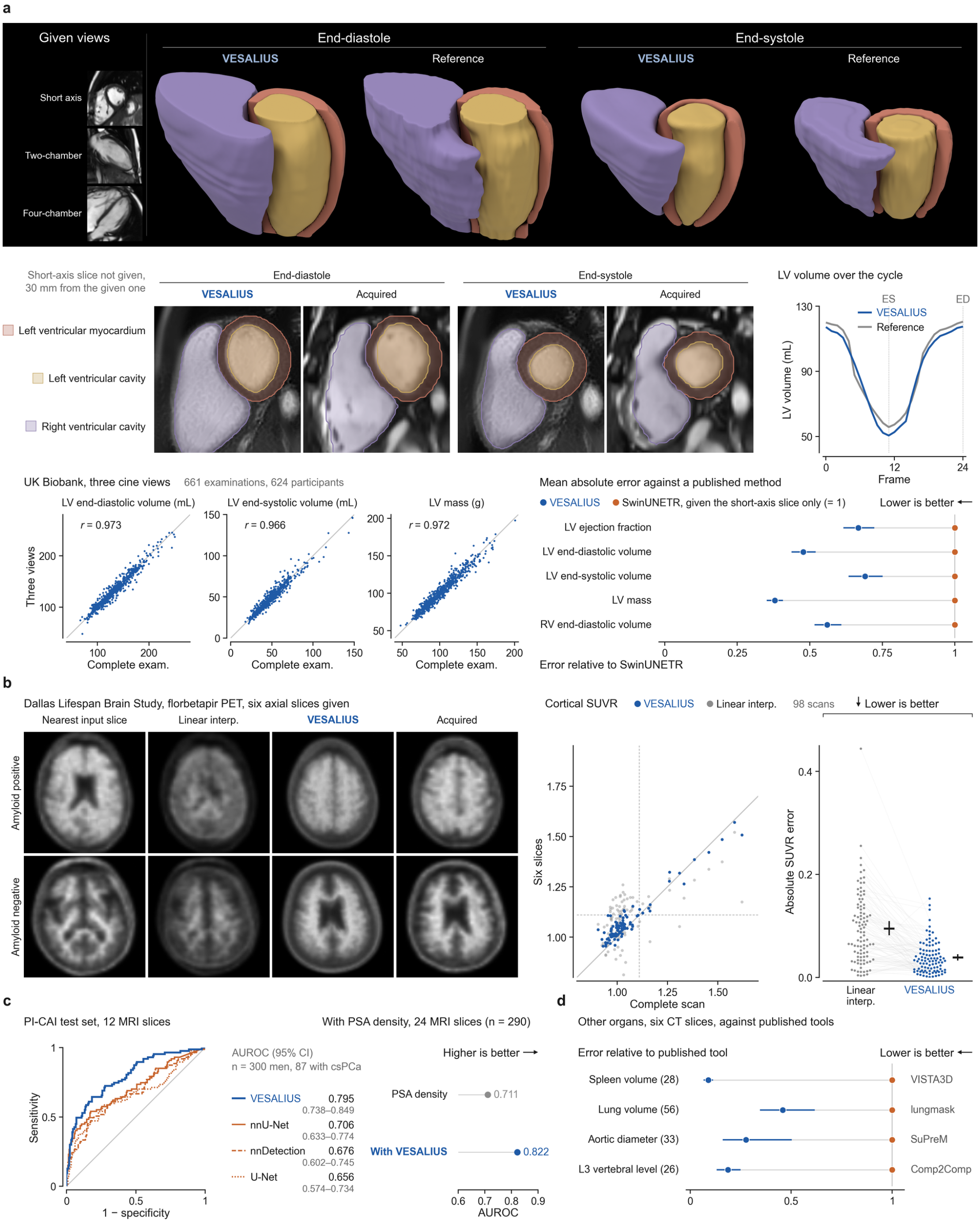

**Fig. 4: Measurements from a few slices agree with the complete scan.** a, Cardiac cine MRI. Top, one test participant: the three given views and the ventricles in three dimensions (VESALIUS and reference). Middle, a short-axis slice that was not given, with segmentations, and left ventricular volume over the cycle. Bottom, UK Biobank (661 examinations from 624 participants): left, three measurements from the three views against the complete examination (grey line, identity; r, Pearson correlation); right, mean absolute error of five measurements relative to that of SwinUNETR, retrained on and given only the short-axis slice (= 1). b, Florbetapir PET from six axial slices. Left, two scans midway between two given slices. Middle, cortical SUVR against the complete scan (98 scans, 14 amyloid-positive; dashed lines, positivity threshold 1.11). Right, absolute SUVR error per scan with linear interpolation and with VESALIUS (lines, same scan; black,

mean with 95% CI). c, Prostate MRI. Left, receiver operating characteristic curves for clinically significant prostate cancer (csPCa) from the image-based score of VESALIUS (12 slices) and from three released models given the interpolated volumes ($n = 300$, 87 with csPCa; AUROC with 95% CI). Right, men with prostate-specific antigen (PSA) available ($n = 290$, 85 with csPCa): AUROC of PSA density from the recorded gland volume, and of a risk score combining the image-based score from 24 slices with PSA density from the model’s gland volume (difference, 0.111; 95% CI, 0.054–0.167). d, Measurements from six CT slices: error relative to that of a published method given the same slices (= 1; n in parentheses). In a (bottom right) and d, dots, ratio of mean errors; error bars, 95% CI (paired bootstrap). UK Biobank reference values came from automated segmentation. ED, end-diastole; ES, end-systole; LV, left ventricular; RV, right ventricular; SUVR, standardized uptake value ratio.

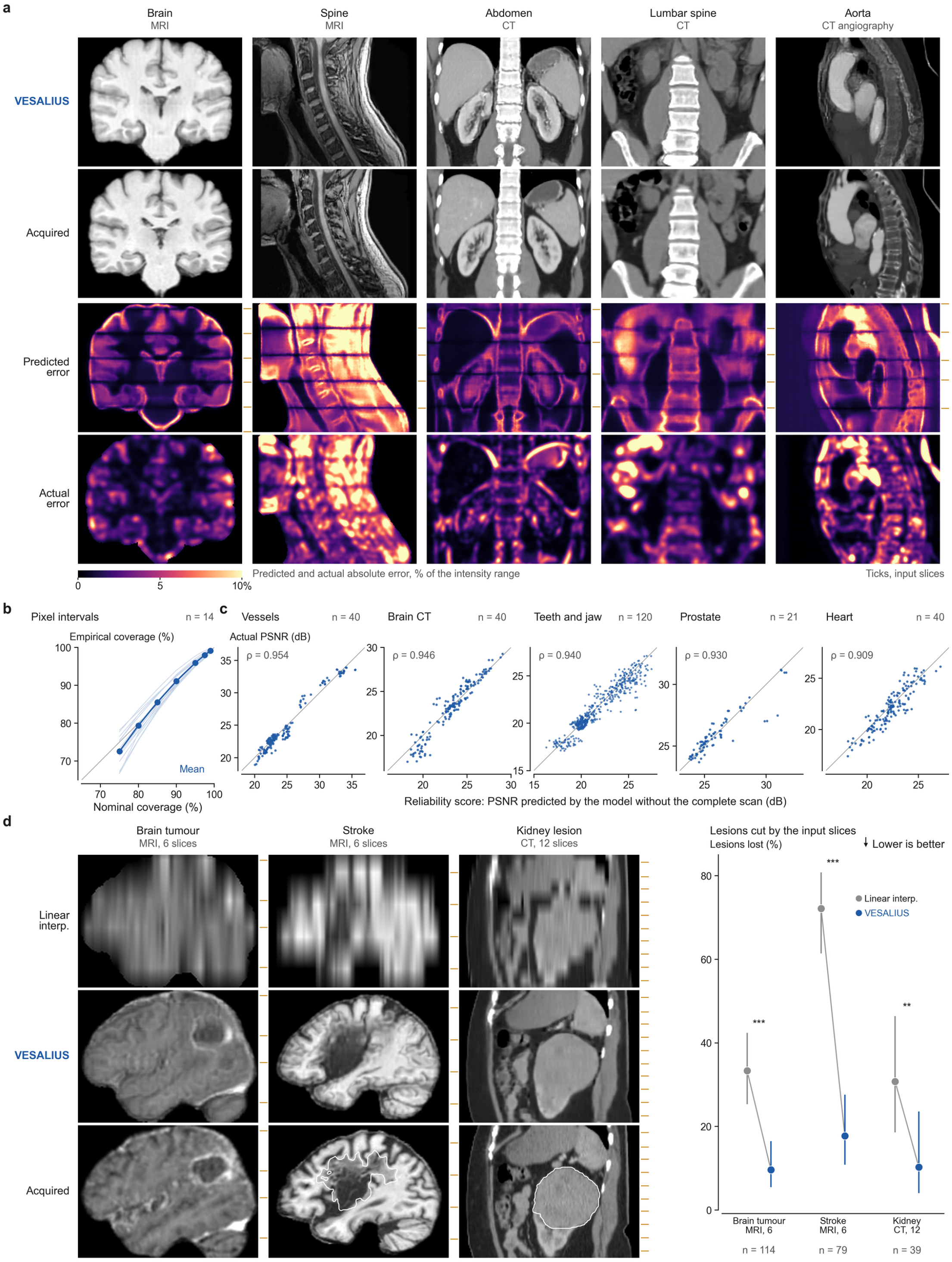

**Fig. 5: Predictions preserve lesions and carry calibrated error estimates.** a, Five test examinations, each reconstructed from six input slices. Rows: the plane generated by VESALIUS perpendicular to the input slices, the acquired image, the per-pixel error predicted by the model and the actual absolute error (local mean), both errors on one colour scale (percentage of the intensity range); ticks, input slices that cross the displayed plane. b, Empirical against nominal coverage of per-pixel prediction intervals in 14 settings (body regions; thin lines) and their mean (thick line). c, Actual peak signal-to-noise ratio (PSNR) against the reliability score of each examination in five of the 16 settings evaluated. The score is the PSNR that the model predicts from its own signals, without access to the complete scan; one point per examination and input condition (as acquired,

with added noise, with altered contrast or rotated by 30°); $\rho$, Spearman correlation over all points; n, examinations. d, Lesions intersected by the input slices; a lesion was counted as lost when its contrast with the surrounding tissue was less than half of that in the acquired image. Left, one test example per lesion group (brain tumour and stroke MRI, six slices; kidney lesion CT, 12 slices): linear interpolation, VESALIUS and the acquired image through the lesion (white outline on the acquired image, reference lesion, for stroke and kidney; amber ticks, input slices). Right, percentage of lesions lost with linear interpolation (grey) and with VESALIUS (blue) (brain tumours $\geq 5$ mL, $n = 114$; stroke lesions $\geq 5$ mL, $n = 79$; kidney lesions, $n = 39$); error bars, Wilson 95% CIs. Two-sided exact McNemar tests, unadjusted: brain tumour $P = 4.6 \times 10^{-7}$, stroke $P = 2.6 \times 10^{-12}$, kidney $P = 0.0078$; **$P < 0.01$, ***$P < 0.001$.

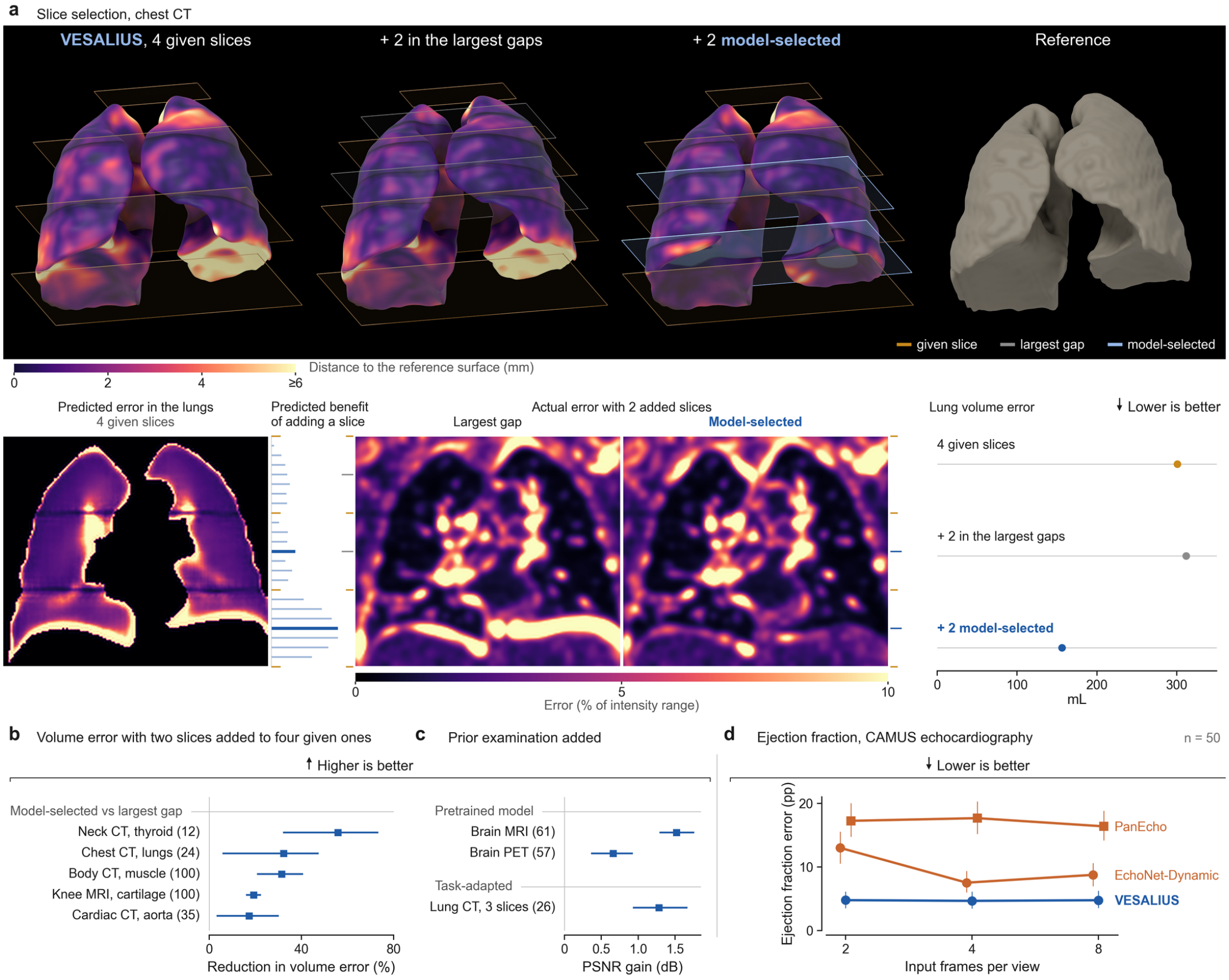

**Fig. 6: The model guides further acquisition.** a, One chest CT test examination (lung volume). Top, lung surfaces predicted from four given axial slices (amber), after two further slices placed in the largest gaps (grey) or chosen one at a time by the model from its predicted error (blue), and the reference segmentation; colour, distance to the reference surface. Bottom, from left: predicted error within the lungs from the four given slices, with the predicted benefit of a slice at each candidate position (bars, from the four given slices; dark blue, positions chosen); the actual error on a coronal plane after either pair of added slices (same colour scale); and the lung-volume error (reference volume, 5,885 mL): 301 mL from the four given slices, 312 mL with largest-gap and 156 mL with model-selected slices. b, Reduction in volume error when the two added slices are chosen by a score from the model’s own outputs (predicted error or uncertainty about the volume; Methods) rather than placed in the largest gaps; points, relative reduction; error bars, 95% CI (bootstrap over examinations); n in parentheses; prostate MRI is shown in Extended Data Fig. 6c. c, PSNR gain from adding the prior examination to six current slices for brain MRI and brain PET (pretrained model), and to three current slices for lung CT (adapted to this setting); points, mean; error bars, 95% CI; other settings in Supplementary Table 9. d, Ejection-fraction error in echocardiography ($n = 50$) against input frames per view for VESALIUS, and for EchoNet-Dynamic and PanEcho given the same frames interpolated to a full clip; end-diastolic and end-systolic frames were generated by the model; points, mean; error bars, 95% CI (bootstrap over examinations). The 95% CI of each difference from VESALIUS excluded zero. pp, percentage points; PSNR, peak signal-to-noise ratio.